\documentclass[11pt]{article}
\usepackage{lineno}
\usepackage{graphicx}
\usepackage{float}
\usepackage{booktabs}
\usepackage{amsmath,amsfonts, amssymb, bbm,mathtools,relsize,exscale}
\usepackage{mathrsfs}
\usepackage{dsfont}
\usepackage[OT1]{fontenc}
\usepackage[utf8]{inputenc}
\usepackage{lmodern} 
\usepackage{caption}
\usepackage[linesnumbered,ruled,vlined]{algorithm2e}
\usepackage[inline,shortlabels]{enumitem}
\usepackage{subcaption}
\usepackage{soul}
\usepackage[normalem]{ulem}

\graphicspath{ {figs/} }

\usepackage{refcount,nameref,zref-xr,zref-user} 
\zxrsetup{toltxlabel} 
\usepackage{url}
\usepackage[colorlinks,citecolor=blue,urlcolor=blue]{hyperref}

\makeatletter%
\@ifclassloaded{imsart}{%
    \bibliographystyle{imsart-nameyear}
    \usepackage{amsthm,amsmath,amssymb}

    \startlocaldefs

    \theoremstyle{definition}
    \newtheorem{theorem}{Theorem}
    \newtheorem{lemma}{Lemma}
    \newtheorem{remark}{Remark}
    \newtheorem{definition}{Definition}
    \newtheorem{assumption}{}
    \newtheorem{condition}{}
    \newtheorem{example}{Example}[section]
    \newtheorem{corollary}{Corollary}

    \endlocaldefs
}{%
  \makeatletter
    \@ifclassloaded{biom}{
    \bibliographystyle{biom} 
    }{
    \bibliographystyle{biometrika}
    }
    \makeatother
    
  \@ifclassloaded{biometrika}{

    \usepackage{newtxtext}
    \usepackage[subscriptcorrection]{newtxmath}

    \usepackage{natbib}

    \makeatletter
    \renewcommand{\algocf@captiontext}[2]{#1\algocf@typo. \AlCapFnt{}#2} 
    \def\@algocf@capt@plain{top}
    \renewcommand{\algocf@makecaption}[2]{%
      \addtolength{\hsize}{\algomargin}%
      \sbox\@tempboxa{\algocf@captiontext{#1}{#2}}%
      \ifdim\wd\@tempboxa >\hsize
        \hskip .5\algomargin%
        \parbox[t]{\hsize}{\algocf@captiontext{#1}{#2}}
      \else%
        \global\@minipagefalse%
        \hbox to\hsize{\box\@tempboxa}
      \fi%
      \addtolength{\hsize}{-\algomargin}%
    }
    \makeatother

    \jname{Biometrika}
      \jyear{2026}
      \jvol{112}
      \jnum{1}
      \cyear{2026}
      \accessdate{Advance Access publication on 14 February 2026}

      \received{22 December 2026}
      \revised{22 December 2026}

      \markboth{S.V. Balkus and N.S. Hejazi}{Biometrika style}

    \newcommand{\authorlist}{
      \author{S.V.~BALKUS \and N.S.~HEJAZI}
      \affil{Department of Biostatistics,
         Harvard T.H. Chan School of Public Health,\\
    665 Huntington Avenue, Boston, MA 02115
    \email{sbalkus@g.harvard.edu} \email{nhejazi@hsph.harvard.edu}}
    }
  }{
  \@ifclassloaded{biom}{

  \makeatletter
  \def\proof{\@ifnextchar[{\@proof}{\@proof[Proof]}}
  \def\@proof[#1]{%
  \reset@font\rm \trivlist \item[\hskip \parindent%
  {\reset@font~~ \it #1.}]}

  \@namedef{proof*}{\@ifnextchar[{\@sproof}{\@sproof[Proof]}}
  \def\@sproof[#1]{%
  \reset@font\rm \trivlist \item[\hskip \labelsep%
  {\reset@font\it #1.}]}
  \@namedef{endproof*}{\endtrivlist}

  \makeatother

}{
  \usepackage{arxiv}
  \usepackage{standalone}
  \usepackage{multirow}
  \usepackage{setspace}
  \usepackage{amsthm}
  \usepackage[round]{natbib}

  \newtheorem{theorem}{Theorem}
  
  \newtheorem{remark}{Remark}
  
  \newtheorem{corollary}{Corollary}
  \newtheorem{proposition}{Proposition}

  \makeatletter
    \renewenvironment{proof}[1][\proofname]{\par
      \pushQED{\qed}%
      \normalfont \topsep6\p@\@plus6\p@\relax
      \trivlist
      \item[\hskip\labelsep
            \itshape 
        \ifx#1\proofname
          #1
        \else
          \proofname\ #1
        \fi
        \@addpunct{.}]\ignorespaces
    }{%
      \popQED\endtrivlist\@endpefalse
    }
    \makeatother

  {\theoremstyle{definition}}
  {\theoremstyle{definition}}
  {\theoremstyle{definition}\newtheorem{example}{Example}[section]}

  \newcommand{\authorlist}{
    Salvador V.~ Balkus \\
    Department of Biostatistics,\\
    Harvard T.H. Chan School of Public Health,\\
    \texttt{sbalkus@g.harvard.edu}\\
    \And
    Nima S.~Hejazi \\
    Department of Biostatistics,\\
    Harvard T.H. Chan School of Public Health,\\
    \texttt{nhejazi@hsph.harvard.edu}\\
  }
  }
}
}
\makeatother

\usepackage{bm}

\newcommand{\titlepaper}{Quickly approximating a learning algorithm while preserving its statistical rate}
\newcommand{\abstractpaper}{
  In many statistical problems, especially in semi-parametric estimation for missing data and causal inference, estimators of nuisance parameters are required to converge in loss-based dissimilarity to the true underlying function at a “fast” rate. Non-parametric estimators possessing favorable convergence rates may be constructed using a tensor product model or some other form with an extremely large number of parameters. As such, they are often too computationally intensive to fit on modern datasets, even those with a moderate number of variables or observations. In this work, we describe a random approximation strategy that can reduce the time complexity of fitting such learning algorithms while preserving their desirable fast convergence rate guarantees. This strategy works by optimizing over a random subset of parameters asymptotically equivalent to the full set. We analyze finite-sample error bounds and identify asymptotically negligible parameter updates for a random sequence of risk minimizers over a growing subset of the parameters of a full model. As a case study of our approach, we develop \textit{RandomHAL}, a fast approximation to the computationally demanding Highly Adaptive Lasso (HAL) estimator. We demonstrate its efficacy for statistical learning and causal inference problems through simulation experiments. The approximation methods we describe are relevant for adapting statistical learning procedures based on tensor products, such as tensor product splines, wavelets, and series regression, to datasets of the size commonly encountered in contemporary studies in the biomedical and health sciences.
}

\newcommand{\E}{\mathsf{E}}

\newcommand{\R}{\mathbb{R}}

\renewcommand{\P}{\mathsf{P}}

\newcommand{\1}{\mathbbm{1}}
\newcommand{\I}{\mathcal{I}}

\DeclareMathOperator*{\argmin}{\arg\!\min}

\usepackage[dvipsnames]{xcolor}

\makeatletter
\@ifclassloaded{biom}{%

\title[\titlepaper]{\titlepaper}

\author{Anonymous}

}{%
    \@ifclassloaded{biometrika}{
    \authorlist
    \date{\today}
    }{
  \author{\authorlist}
  \date{\today}
  }
}
\makeatother

\begin{document}

\makeatletter
\@ifclassloaded{biom}{

\date{{\it Received September} 2026. {\it Revised September} 2026.  {\it
Accepted September} 2026.}



\pagerange{\pageref{firstpage}--\pageref{lastpage}} 
\volume{64}
\pubyear{2026}
\artmonth{September}


\doi{xx.xxxx/x.xxxx-xxxx.xxxx.xxxxx.x}


\label{firstpage}


\begin{abstract}
\abstractpaper
\end{abstract}

%



\maketitle

}{
  \title{\titlepaper}
  \maketitle
  \makeatother
  \begin{abstract}
    \abstractpaper
  \end{abstract}

}

\captionsetup[table]{skip=10pt}

\section{Introduction}\label{intro}

When estimating a target function using a statistical learning procedure, an
estimator ought to excel in two areas: \textit{theoretical robustness} and
\textit{computational efficiency}. An estimator may be called
\textit{theoretically robust} if it has been mathematically proven to possess a
fast (asymptotic) convergence rate, meaning that it converges to the true,
underlying target function quickly, and in a large function class, as sample
size grows. An estimator is \textit{computationally efficient} if it has a low
time complexity, so that the amount of time that the algorithm takes to
run does not grow too quickly with the sample size.

Sometimes, these desiderata lead to a tradeoff: an estimator that excels in
terms of one will not perform well in the other. As an example, consider
splines. \cite{Stone1994} showed that when the underlying data are
multidimensional, estimators based on tensor product splines can converge at
fast rates to the true underlying function while relying on minimal assumptions
regarding shape and smoothness. But, in $d$ dimensions, tensor product spline
estimators that use regularization to select knot points can have time
complexity $O(n^2 2^d)$~\citep{Benkeser2016, rugamer2024scalable}. This limits
their computational tractability within important modern health science
contexts like studies using electronic health records or -omics data.

On the other hand, tree-based learners like random forests~\citep{Breiman2001}
or XGBoost~\citep{xgboost} are flexible and fast to fit. However, with many
different possible heuristics for building trees, it can be challenging to
connect theoretical results to the wide variety of algorithms typically
deployed in practice; see, for instance,~\cite{Biau2008, Wager2018,
Rokov2020, Gao2022}. Versions that lack rate guarantees may not be theoretically
justified in settings such as semi-parametric estimation in causal inference,
where nuisance estimators need to converge at certain, well-studied
rates~\citep{van2011targeted, Chernozhukov2018} for statistical inference to be
valid.

We propose a widely applicable framework for approximating a statistical
learning algorithm in a manner that preserves its underlying convergence rate.
As a case study, we apply this framework to the Highly Adaptive Lasso
(HAL)~\citep{Benkeser2016, vanderLaan2017, bibaut2019}, a tensor product spline
estimator that performs empirical risk minimization subject to $\ell_1$
regularization. This allows us to develop \textit{RandomHAL}, a random
approximation of the HAL estimator that preserves HAL's fast rate while
attaining a time complexity of just slower than $O(n^2)$, or even up to $O(dn\log n)$ for certain versions of the estimator, which matches that of tree-based
algorithms~\citep{breiman1984classification}.

\textbf{Contributions and Organization}. To facilitate the analysis of
rate-preserving approximations, after a mathematical background
(Section~\ref{sec:background}), we
describe convergence conditions for an \textit{approximation process}, which we define as a sequence of risk minimizers over random growing subsets of the parameters of a full model (Section~\ref{sec:methods}). Building on the notion of approximation processes, we develop finite-sample error bounds (1) for optimizers over a uniformly random subset of parameters and (2) under specific regularization schemes, for optimizers in which certain parameters are excluded from the model. We use these to argue that models that exclude large subsets of parameters still preserve the asymptotic convergence rate of the original estimator (Section~\ref{sec:lla}).
In the case of a model linear in some collection of features, this leads to
several useful heuristics (Section~\ref{sec:illustration})
and an efficient sampling scheme (Section~\ref{sec:computation})
that reduces the time complexity for fitting such a model to slightly slower
than $O(n^2)$ or, in some cases, $O(dn \log n)$. RandomHAL, a novel estimator,
is developed as an application of our theory, and evaluated in
simulation experiments (Section~\ref{sec:sim})
to demonstrate the benefits of our proposed framework.

\section{Background and notation}\label{sec:background}

Consider observing independent and identically distributed units $O_1, \ldots,
O_n$, where each $O \sim \P$, an unknown data-generating law common across $O$.
Let $O = (Y, W)$, where $W$ is a $d$-length vector of features or covariates.
We take as our goal the estimation of a function $f^\star$ of $W$ within a
function class $\mathscr{F}$, defined as minimizing the expected risk $R(f) =
\E_{\P}[L(f; O)]$ of a loss $L$; that is, $f^\star \in \argmin_{f\in \mathscr{F}}
\E_{\P}[L(f; O)]$. Throughout, we assume $R(f) \geq 0$ and that it has a minimum. Typically, one
constructs an estimator $\hat{f}$ by minimizing $\widehat{R}$, the empirical
risk subject to a regularizer $r$:
\begin{equation*}
    \hat{f} \in \argmin_{f\in \mathscr{F}} \widehat{R}(f) =
      \argmin_{f\in \mathscr{F}} \frac{1}{n}\sum_{i=1}^nL(f; O_i) + r(f) \ .
\end{equation*}

\noindent Examples of losses include squared loss for learning a conditional
mean, or binary log-loss for learning a conditional probability; examples of
regularizers include lasso ($\ell_1$) or ridge ($\ell_2$) penalties. Since
these optimization problems typically must be solved on a computer, it is
common to represent functions $f \in \mathscr{F}$ by some high-dimensional
vector of $p$ parameters $\beta \in \R^p$, $p$ possibly growing with $n$, so
that $\mathscr{F} = \{f_\beta : \beta \in\R^p\}$. Note that we use $d$ to
denote the dimension of $W$ and $p$ to denote the dimension of $\beta$. Usually
$p \gg d$ to ensure the learning algorithm can learn a flexible function of
each of the $d$ inputs. 

Overloading notation, the empirical risk can be represented by
$\widehat{R}(f_\beta) = \widehat{R}(\beta)$; consequently, we are interested in
obtaining an estimator of $f^\star$ by solving $\hat{\beta} =
\argmin_{\beta\in \R^p} \widehat{R}(\beta)$ and then taking the solution
$f_{\hat{\beta}}$ as our estimator. The quality of $f_{\hat{\beta}}$ as an
estimator, or, conversely, the difficulty of estimating a target $f^\star \in
\mathscr{F}$, is often measured by the rate $r_n$ at which $f_{\hat{\beta}}$
converges to $f^\star$ in loss-based dissimilarity as the sample size $n$
grows~\citep{tsybakov2009introduction,vanderVaart2023}:
\begin{equation*}
    \E_{\P}[L(f_{\hat{\beta}};O) - L(f^\star;O)] =
    \lVert f_{\hat{\beta}} - f^\star\rVert^2 = O_{\P}(r^2_n) \ .
\end{equation*}
One way to ensure a fast rate of convergence $r_n$ is to optimize directly over
a chosen $\mathscr{F}$ that is large but still imposes global constraints on
functions contained in $\mathscr{F}$. Such global constraints often result in
the construction of a \textit{tensor product space}~\citep{Lin2000}, in which
functions can be expressed
\begin{equation}
    f_\beta(w) = \sum_{i=1}^n\sum_{S \subset \{1,\ldots, d\}}
      \beta_{i, S}\prod_{j \in S} \phi_{ij}(w) \ ,
\end{equation}
subject to some constraint on the $\beta_{i, S}$. One example is the
Highly Adaptive Lasso (HAL), an empirical risk minimizer subject to $\lVert \beta\rVert_1 \leq M < \infty$ over a tensor product
of $k$\textsuperscript{th}-order splines $\phi_{ij}(w) = \1(W_{ij} \leq w_{j})(w_j - W_{ij})^k$. HAL has been
shown to be consistent for c\`{a}dl\`{a}g functions of bounded sectional
variation; see~\citet{Benkeser2016} and~\citet{vanderLaan2017} for details.
Another is the tensor product of cosine functions $\phi_{ij}(w) =
\sqrt{2}\cos[(i-1)\pi w_j]$ for $i \geq 2$, with $\phi_{1j}(w) = 1$, employed
by~\citet{Zhang2023} to construct consistent estimators over a first-order Sobolev space.

A distinct advantage of tensor product models is their property of attaining
nearly dimension-independent minimax-optimal rates (up to $\log$-factors) over large function classes,
for example, $O_{\P}(n^{-1/3} \log(n)^{2(d-1)/3})$~\citep{bibaut2019,
Fang2021}. However, fitting such models can be extremely computationally
intensive, as assuming all possible interactions between features may exist
requires optimizing up to $n(2^d-1)$ parameters. Attempts to speed up the computation
of such estimators do not appreciably improve their time
complexity~\citep{qiu2023basis, Wang2026}, require hard-to-verify sparsity
assumptions~\citep{Zhang2023}, or only fit in $O(n^3)$ due to use of the kernel
trick~\citep{Schuler2024}.

In the face of such obstacles, one may consider instead adopting an existing
algorithm known to have a low time complexity. Take, for example, the random
forest~\citep{Breiman2001}, with time complexity $O(dn \log n)$. One important
challenge is that such families of algorithms have many variants, defined by,
for example, different hyperparameters such as
tree depth, node splitting, and the like---each of which may affect convergence
rates differently~\citep{syrgkanis2020estimation}. Some variants may not even achieve consistency~\citep{Biau2008}. Furthermore, standard convergence rate
proofs are often tailored to local smoothness assumptions~\citep{Biau2012, Wager2018,
Athey2019, Peng2022}, whose minimax-optimal rates (e.g. $O_{\P}(n^{-1/(2 + d)})$, \cite{stone1980optimal}, for Lipschitz functions)
suffer from the ``asymptotic curse of dimensionality'': they become very
slow when $d$ is even moderately large. These rates are not fast enough for
standard applications in semi-parametric estimation and causal machine
learning~\citep{van2011targeted, Chernozhukov2018}.

To avoid case-by-case derivations, we instead propose an approach that aims to
speed up existing fast-converging algorithms using a general strategy based on
random sampling. Our proposal has roots in ``early stopping''
estimation~\citep{Buhlmann2003, Raskutti2014, Schuler2023}, sieve
estimation~\citep{Shen1994, qiu2021universal}, and random feature methods~\citep{Rahimi2007, Rahimi2008}. In what follows, in the interest of
brevity, we outline proof strategies only briefly, deferring complete formal
derivations to the supplementary materials.

\section{Early-stopping approximation process}\label{sec:methods}

Suppose we have access to an estimator $f_{\hat{\beta}}$ that converges quickly
to a target function $f^\star$ and is a consistent empirical risk minimizer
\cite[Chapter 3]{vanderVaart2023} but is too computationally intensive to
obtain in practice. To resolve this difficulty, one may consider an ``early
stopping'' estimator $f_{\hat{\beta}}^{(m)}$ that optimizes over only $m$
parameters of $f_{\hat{\beta}}$. The error of this
new estimator can be bounded
\begin{equation}
  \lVert f^\star - f_{\hat\beta}^{(m)} \rVert \leq \underbrace{\lVert f^\star -
  f_{\hat\beta} \rVert}_{\text{estimation error}} +
  \underbrace{\lVert f_{\hat\beta}^{(m)} - f_{\hat\beta}
  \rVert}_{\text{approximation error}} = O_{\P}(\max \{r_n, r_m\}) \ ,
\end{equation}
where $r_n$ refers to the \textit{estimation rate} of the original estimator,
$\lVert f^\star - f_{\hat\beta}\rVert = O_{\P}(r_n)$, and $r_m$ is the
\textit{approximation rate} $\lVert f_{\hat\beta}^{(m)} - f_{\hat\beta} \rVert
= O_{\P}(r_m)$ of the loss-based dissimilarity of the early stopping estimator
$f_{\hat\beta}^{(m)}$ compared to that of the original estimator
$f_{\hat\beta}$. 

We describe an approach to construct an approximate estimator
$f_{\hat\beta}^{(m)}$ that obtains the desired convergence rate, $r_n$, so that
the error of the approximate estimator is bounded by the estimation error of
$f_{\hat\beta}$ for the target function $f^\star$. Consider drawing $m$ random indices from $1, \ldots, p$ independently of $O$; denote this
random set $\I_m$. Let $\beta^{(m)} \in \mathbb{R}^{m}$ denote the sub-vector of
parameters over the indices in $\I_m$. Denote the excess risk after optimizing
over $m$ random parameters as
\begin{equation*}
  X_m = \widehat{R}(\hat{\beta}^{(m)}) - \widehat{R}(\hat\beta) \ .
\end{equation*}
We call this random object an \textit{approximation process}, as it describes
the behavior of a growing approximation random in $\I_m$. Since $\I_m \perp\!\!\!\perp O$, expected values over $\I_m$ will treat the data as fixed. The idea is that if $X_m$ converges quickly to zero, the approximation of $f_{\hat{\beta}}$ by $f_{\hat{\beta}}^{(m)}$ will converge at the same rate as the original estimator, which we encode in the following proposition. 

\makeatletter
\@ifclassloaded{article}{
    \newpage
}
\makeatother

\begin{proposition}\label{prop:rate-pres}
    Suppose that any estimator $\hat{f} \in \mathscr{F}$ converges to $f^\star \in \mathscr{F}$ in loss-based dissimilarity $\lVert \hat{f} - f^\star\rVert^2 = O_{\P}(r_n^2)$ if $\widehat{R}(\hat{f}) \leq \widehat{R}(f^\star) + O_{\P}(r_n^2)$. Let $X_m$ denote the excess risk of an early stopping estimator $\hat{f}^{(m)} \in \mathscr{F}$ that satisfies $\E_{\I_m}(X_m) = O_{\P}(r_n^2)$. Then,
    \begin{equation*}
        \lVert \hat{f}^{(m)} - f^\star\rVert^2 = O_{\P}(r_n^2)\ .
    \end{equation*}
\end{proposition}

The condition $\widehat{R}(\hat{f}) \leq \widehat{R}(f^\star) + O_{\P}(r_n^2)$ is typical to establish rates in the empirical risk minimization literature: it states that $\hat{f}$ is the true minimizer up to a ``slack'' of $O_{\P}(r_n^2)$. The central theme of this paper will be to decide how to spend the slack $O_{\P}(r_n^2)$ to enable faster computation. The canonical example is Theorem 3.2.5 of \cite{vanderVaart2023} (also presented by \cite{kosorok2008introduction}), which can be used to establish rates for many M-estimators, but \cite{Shen1994} also utilize this condition, as does \cite{Massart2007} albeit in a non-asymptotic way (e.g. their Theorem 8.3). We analyze the construction $\E_{\I_m}(X_m)$ to understand the error of an early-stopping estimator for which the corresponding approximation process converges to zero. 

\section{Asymptotic behavior of an approximation process}\label{sec:lla}

To develop a fast early-stopping scheme that preserves the rate of the original
estimator, we aim to construct an approximation process that vanishes
asymptotically in $n$. To accomplish this, one might consider two strategies:
(1) choosing the number of updated parameters $m$ to be appropriately proportional to $n$, and (2)
leaving out a set of parameters that, when sampled, yield a risk reduction that is asymptotically negligible. In this section, we use $f =\omega(g)$ to denote that $f$ grows strictly faster than $g$. Suppose $p$ may grow with $n$, so $p = p_n$. We begin with a preliminary remark:

\begin{remark}[Sampling without replacement]\label{rem:basic-rate}
  If the full model $f_{\hat{\beta}}$ contains $O(p_n)$ parameters and
  converges in loss-based dissimilarity at rate $O_{\P}(r_n^2)$, then any
  random approximation $f_{\hat{\beta}}^{(m)}$ optimizing over $m =
  \omega(p_n)$ parameters sampled without replacement will also converge at
  $O_{\P}(r_n^2)$.
\end{remark}

Remark~\ref{rem:basic-rate} follows
because an approximation with $m = \omega(p_n)$ will eventually exhaust every
possible parameter. Once $m = p$ is reached, there is no approximation error. Of course, this tells us nothing about how the error decays sample over sample---failing to rule out, for instance, error that stays the same until the very last parameter is sampled---nor does it help us if it is not computationally feasible to
sample a subset of $\beta$ without replacement, which sometimes might occur if
the full model is too large. Therefore, let us analyze the finite sample error
update under a basic strategy: uniform sampling, with or without replacement. In the following theorems, we employ some additional notation. For vectors $v, u$, $\|v\|_u^2 := \sum_{j=1}^p u_j v_j^2$, and for a matrix $H$, $D_H$ denotes the diagonal of $H$. 

\begin{theorem}\label{thm:lla}
Consider a regularized empirical risk $\widehat{R}(\beta) = \bar{L}(\beta) + r(\beta)$, where $\bar{L}(\beta) = n^{-1} \sum_{i=1}^n L(\beta, O_i)$ is a convex, differentiable loss and $r(\beta) = \sum_{j=1}^p r_j(\beta_j)$ a convex, separable regularizer. Let $\hat\beta \in \arg\min_{\beta \in \R^p} \widehat{R}(\beta)$ for $p \geq 2$, and suppose there exists a symmetric positive semi-definite matrix $H \succeq 0$ such that
\begin{equation}\label{eq:mat-upper-bound}
  \bar{L}(\beta) \leq \bar{L}(\hat\beta) + \langle \nabla \bar{L}(\hat\beta), \beta - \hat\beta \rangle + \frac{1}{2}(\beta - \hat\beta)^\top H (\beta - \hat\beta)\ .
\end{equation}

Let $\I_m \subseteq \{1, \ldots, p\}$ be a set of random indices not dependent on the observed data $O$, and $\hat{\beta}^{(m)} = \arg\min_{\beta \in \R^p: \beta_j = 0 \;\forall j \notin \I_m} \widehat{R}(\beta)$. If elements of $\I_m$ are drawn uniformly at random without replacement then the excess risk $X_m$ satisfies, for a $G \leq \widehat{R}(0) - \widehat{R}(\hat{\beta})$,
\begin{equation*}
  \E_{\I_m}[X_m]
  \leq \frac{1}{2}\Big(1 - \frac{m}{p}\Big)\Bigg[2G + \frac{m}{p - 1}\|\hat\beta\|_{D_H}^2 + \Big(1 - \frac{m}{p - 1}\Big)\,\hat\beta^\top H \hat\beta\Bigg] \ .
\end{equation*}
If instead they are drawn uniformly at random with replacement then
\begin{equation*}
  \E_{\I_m}[X_m]
  \leq \frac{1}{2}\Big(1 - \frac{1}{p}\Big)^m \Bigg(2G + \max\!\big\{\|\hat\beta\|_{D_H}^2,\, \hat\beta^\top H \hat\beta\big\}\Bigg) \ .
\end{equation*}

More specifically, $G =-\sum_{j=1}^p \nabla_j \bar{L}(\hat\beta)\hat\beta_j - r_j(0) + r_j(\hat\beta_j)$, so if $r(\beta) = 0$, then by first-order optimality conditions, $G = 0$.
\end{theorem}

We note some important facts about this theorem. First, the positive semi-definiteness assumption is fairly weak: intuitively, it means that the loss is bounded above by a squared loss. Squared loss over a linear basis model $\Phi\beta$ satisfies this assumption with $H = n^{-1}\Phi^\top \Phi$ which is guaranteed positive semi-definite, and logistic loss also satisfies this bound with $H = 0.25n^{-1}\Phi^\top \Phi$. Canonical generalized linear models with bounded linear predictors satisfy $H = cn^{-1}\Phi^\top \Phi$ for some constant $c$. More generally, any loss with a $C$-Lipschitz gradient satisfies it with $H = C I$.

Second, in many problems, regularization enforces some bound on a norm $\lVert \beta \rVert_q$, which simplifies the above expressions considerably. For example, solving a lasso problem over some basis enforces $\lVert \beta \rVert_1 \leq M$ which implies $(m/(p-1))\|\hat\beta\|_{D_H}^2 + (1 - m/(p-1))\,\hat\beta^\top H \hat\beta \leq M^2\max_j H_{jj}$ and $\max\!\big\{\|\hat\beta\|_{D_H}^2,\, \hat\beta^\top H \hat\beta\big\} \leq M^2\max_j H_{jj}$. The important point is that $\E_{\I_m}[X_m] \lesssim 1 - m/p$ without replacement, and $\E_{\I_m}[X_m] \lesssim (1 - 1/p)^m \leq \exp(-m/p)$ with replacement. 

In light of this theorem, suppose $p$ scales like $O(f(n))$; for example, in a tensor product spline, $p
= O(n)$, with $2^d$ treated as a fixed constant. If $G$, $\lVert\hat{\beta}\rVert_{D_H}$, and $\hat{\beta}^\top H \hat{\beta}$ can be bounded $O_{\P}(1)$ (e.g. applying Markov's inequality to the losses and regularizers discussed above), Theorem~\ref{thm:lla} implies that as long as we choose $m = \omega(f(n))$, or $m = \omega(f(n)\log
f(n))$ for sampling with replacement, the early-stopping approximation-based
estimator will be asymptotically consistent. This is because eventually (as noted in Remark \ref{rem:basic-rate}), sampling without replacement will exhaust the entire basis to yield $X_m = 0$, and sampling with replacement will produce $X_m = O_{\P}(1/n)$, satisfying Proposition \ref{prop:rate-pres}. This finding motivates general random approximations, including the case study we develop and detail in Section~\ref{sec:illustration}. 

\begin{figure}
\centering
\begin{subfigure}{0.5\textwidth}
  \centering
  \includegraphics[width=1\linewidth]{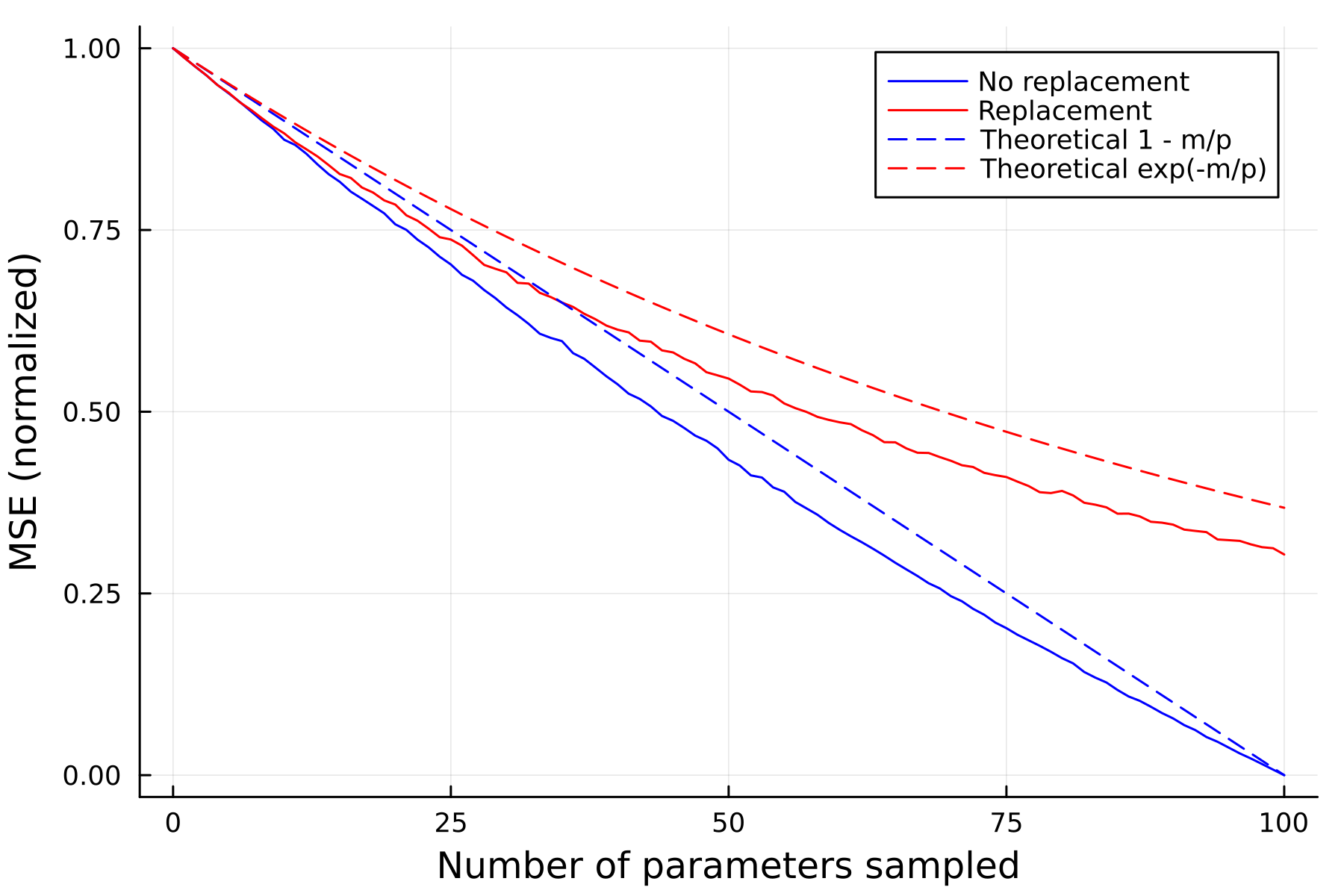}
  \caption{Uncorrelated covariates}
  \label{fig:linear-uncorr}
\end{subfigure}%
\begin{subfigure}{0.5\textwidth}
  \centering
  \includegraphics[width=1\linewidth]{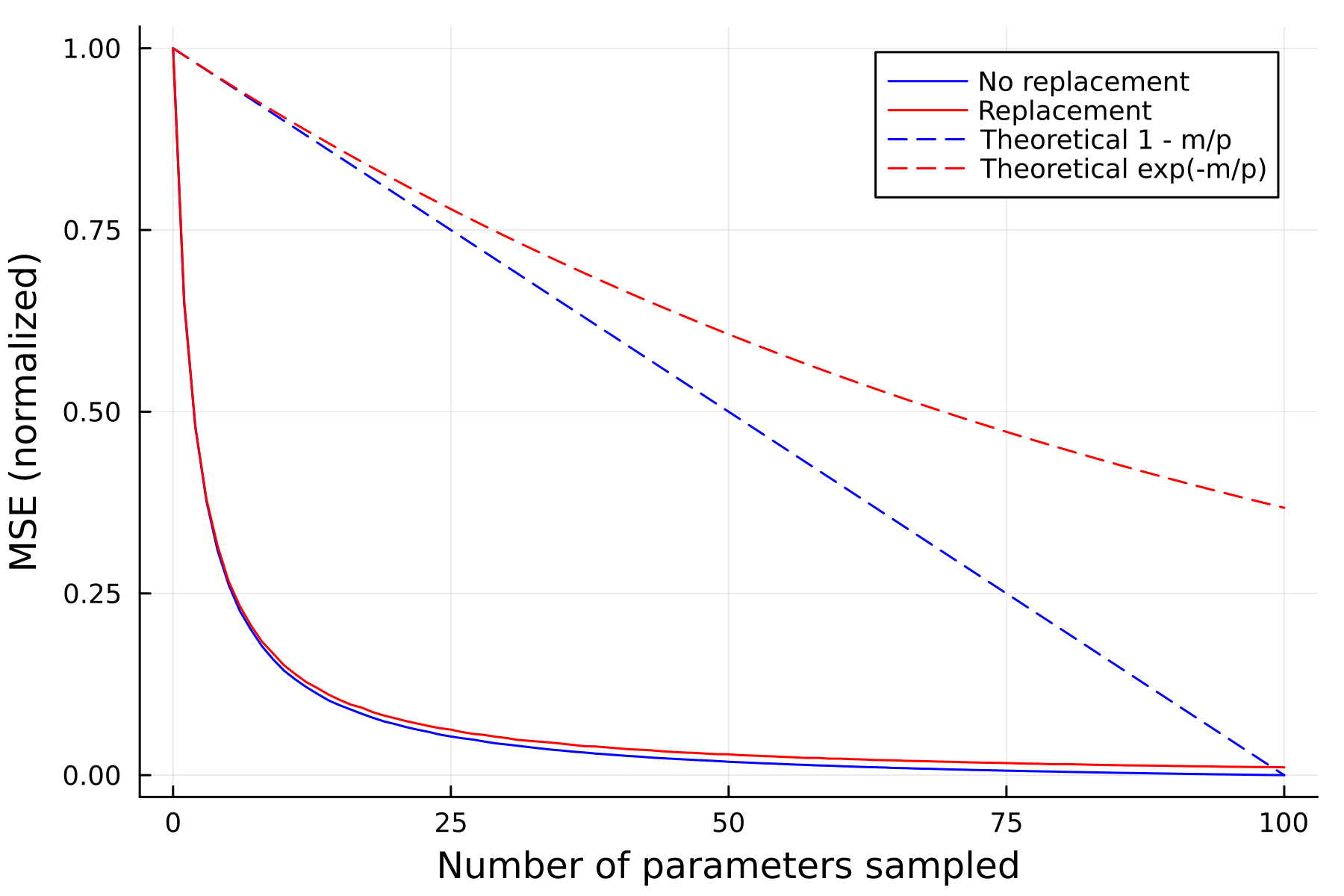}
  \caption{Correlated covariates ($\rho = 1/9$)}
  \label{fig:linear-corr}
\end{subfigure}
\caption{Average normalized difference in MSE between a full model and
uniformly-sampled early-stopping approximation for a linear regression over
100 covariates with $n = 400$. The simulation was run with 500 replicates,
with covariates drawn from a multivariate normal distribution and an outcome
from a raised cosine distribution.}
\label{fig:test}
\end{figure}

In a practical situation we do not necessarily expect to sample almost every parameter; the point of this theorem is to highlight that optimizing over growing random subsets will both continually decrease the loss and preserve the asymptotic rate that we hope to achieve if sufficient parameters are sampled. As an illustration, Figures~\ref{fig:linear-uncorr}
and~\ref{fig:linear-corr}
demonstrate the theoretical bounds of Theorem~\ref{thm:lla}
for a simple regression model, fit by ordinary least squares (OLS), in two
synthetic data-generating processes. In the first, with uncorrelated
covariates, the empirical average across Monte Carlo replicates of the mean squared
error (MSE) between a linear model fit using all parameters and an approximate
linear model fit using only a subset of the parameters matches the worst-case
bound very closely. Hence, reducing the approximation error to an arbitrarily
small quantity requires sampling almost every covariate. By contrast, in the
second, with all covariates moderately correlated ($\rho = 1/9$), the
theoretical bounds are loose, and a small average MSE can be obtained by only
sampling a relatively small number of parameters. From this observation we
conclude that it may be beneficial to restrict the pool of
parameters to be sampled to reduce $p$ and prioritize sampling those with
the largest anticipated impact on reducing the estimator's risk.

When the parameter update is asymptotically negligible in terms of risk
reduction, then that parameter can be safely excluded from the approximate
estimator. Such a phenomenon can arise under relatively mild assumptions on the
risk $\widehat{R}$. 

\makeatletter
\@ifclassloaded{article}{
    \newpage
}
\makeatother

\begin{theorem}[Subset sampling]\label{thm:main-bound}
  Let $\widehat{R}(\beta) =  \bar{L}(\beta) + r(\beta)$ be a
  convex risk with subgradient $\nabla \widehat{R}$ and regularizer $r$
  satisfying $C_1 \lVert \hat{\beta} \rVert_q \leq r(\hat{\beta}) \leq C_2$ with constants $C_1$, $C_2 > 0$. Let $\nabla
  \widehat{R}(\hat\beta^{(m)})$ be a subgradient that is zero in every coordinate
  already sampled, which exists because $\hat{\beta}^{(m)}$ is optimal over those
  coordinates. Then, letting $\I_m^c$ denote unsampled parameters,
  \begin{equation*}
    X_m \leq \frac{C_2}{C_1} \lVert \nabla\widehat{R}(\hat{\beta}^{(m)})_{\I_m^c}\rVert_{q^*} \ ,
  \end{equation*}
  where $q^*$ denotes the H\"{o}lder conjugate of $q$ satisfying $1 / q + 1 / q^* = 1$ (with $q^* = \infty$ for $q = 1$).
\end{theorem}

The proof follows by combining facts about subgradients with H\"{o}lder's inequality and the assumed bound on the regularizer. Theorem~\ref{thm:main-bound}
indicates that if the largest partial subderivative $\nabla_j \widehat{R}$ shrinks with
$n$ at an appropriate rate, the update of parameter $j$ will become
asymptotically negligible. 
Using this idea, one can construct an approximation whose error becomes asymptotically negligible even after omitting a possibly
large number of parameters, by reasoning about its partial subderivatives: 

\begin{corollary}[Asymptotic subsets]\label{thm:main-corollary}
Under the assumptions of Theorem \ref{thm:main-bound}, suppose 
\begin{equation*}
    \frac{C_2}{C_1}|\I_m^c|^{1 - 1/q}\max_{j \in \I_m^c} |\nabla_j\widehat{R}(\hat{\beta}^{(m)})| = O_{\P}(r_n^2)\ .
\end{equation*}
Then,
\begin{equation*}
  X_m = \widehat{R}(\hat{\beta}^{(m)}) - \widehat{R}(\hat{\beta}) =
    O_{\P}(r_n^2) \ .
\end{equation*}
\end{corollary}

The proof follows from applying a property of $q$-norms and then Theorem~\ref{thm:main-bound}. Next, we will put Theorem~\ref{thm:lla} and
Corollary~\ref{thm:main-corollary} to
use to construct an approximation to a tensor product spline estimator that is
asymptotically equivalent to the original estimator, preserving an
$o_{\P}(n^{-1/4})$ convergence rate while only randomly sampling a subset of
``asymptotically favorable'' features from the full set of features required to
define the original estimator.

\section{Illustration: Tensor Product Splines and RandomHAL}\label{sec:illustration}

Suppose we aim to fit a conditional expectation function $\E(Y \mid W)$ at rate
$o_{\P}(r_n) = o_{\P}(n^{-1/4})$, a common nuisance estimation task in the
construction of doubly robust, semi-parametric efficient estimators of
statistical target parameters of causal effect
estimands~\citep{van2011targeted, Chernozhukov2018}. Specifically, we will
consider the tensor product spline model
\begin{equation}
  f_\beta(w) = \Phi(w) \beta = \sum_{i=1}^n \sum_{S \subset \{1, \ldots, d\}}
  \beta_{i,S}\prod_{j \in S}\1(W_{ij} \leq w_j)(w_{j} - W_{ij})^k \ .
\end{equation}
Here, $f_\beta$ is a linear function over the $k$\textsuperscript{th}-order
spline basis $\Phi(w)$ consisting of features $\phi_{i, S}(w) = \prod_{j \in S}
\1(W_{ij} \leq w_j)(w_{j} - W_{ij})^k$, where $i$ indexes the knot point and
$S$ the terms interacting. Even though minimizing an appropriate loss function
over this function class subject to a constraint like $\lVert \beta \rVert_1
\leq M < \infty$ (that is, the HAL model of~\citet{vanderLaan2017}) achieves
convergence rate better than $o_{\P}(n^{-1/4})$, it requires $p = n(2^d-1)$ parameters, rendering the problem computationally intensive. This challenge
motivates our development of \textit{RandomHAL}
(Algorithm~\ref{alg:example}), an approximate
estimator that improves upon the original HAL estimator in terms of
computational efficiency while maintaining its desirable theoretical
properties.

\begin{algorithm}
  \caption{RandomHAL}
  \label{alg:example}
    Set the number of features to sample as $m = \omega(n) $ and select a set
    of asymptotically negligible features to ignore.

    Construct an approximate basis $\Phi_m$ by sampling $m$ tuples $(i, S, k)$
    and adding each corresponding feature $\phi_{i,S}(w) = \prod_{j\in
    S}\1(W_{ij}\leq w_j)(w_{j} - W_{ij})^k$ to $\Phi_m$.

    Solve $\hat{\beta} = \argmin n^{-1}\sum_{i=1}^n L(\Phi_m(W_i)\beta; O_i) +
    \lambda \lVert \beta \rVert_1$, selecting an optimal choice of $\lambda$
    using cross-validation; set $f_{\hat{\beta}}(w) = \Phi_m(w)\hat\beta$.

\end{algorithm}

By Theorem~\ref{thm:lla}, the
$f_{\hat{\beta}}$ from Algorithm \ref{alg:example}
converges at $o_{\P}(n^{-1/4})$; its $\omega(n)$
parameters can be optimized at a time complexity
$\omega(n^2)$~\citep{Friedman2010}. Since our bounds hold uniformly across $\lambda$, there is no issue with choosing $\lambda$ via cross-validation as long as $\lambda$ remains bounded away from 0. Note that this algorithm can also be easily modified
to accommodate basis constructions other than the HAL basis.

Because the HAL basis contains all $2^d - 1$ possible interactions between
every main-term feature for a given data unit $i$, many of the $\phi_{i,S}(w)$
are expected to be sparse and not contribute significantly to minimizing the
loss function. Consequently, we can use Theorem~\ref{thm:main-bound}
to improve the finite-sample error of the RandomHAL estimator. Let $e = Y -
f_{\hat{\beta}^{(m)}}(W)$ denote the vector of residuals of the HAL estimator
after optimizing over $\hat{\beta}^{(m)}$ parameters. Applying
Theorem~\ref{thm:main-bound} with $\bar{L}(\beta) = (2n)^{-1}\lVert Y - \Phi\beta \rVert_2^2$ and $q =1$ (the lasso penalty) to $\Phi_m = [\phi_j]_{j=1}^p$, we find that $X_m \lesssim \max_{j\in \I_m^c} \lvert \nabla_j\widehat{R}(\hat{\beta}^{(m)})\rvert$, so HAL's $o_{\P}(n^{-1/4})$
convergence rate is preserved even when omitting any parameters satisfying
\begin{equation}\label{eq:hal-grad}
  \lvert \nabla_j\widehat{R}(\hat\beta^{(m)})\rvert = \Big\lvert T\Big(\frac{1}{n}
    e^\top \phi_j(W), \lambda\Big)\Big\rvert =
    o_{\P}(n^{-1/2}) \ ,
\end{equation}
where $T$ represents the soft-thresholding function $T(z, \lambda) =
\text{sign}(z)\max(\lvert z \rvert - \lambda, 0)$. This reveals a few
heuristics regarding which features can be omitted when sampling to achieve
better finite-sample error; in fact, in the following, we will argue that certain features are even $o(n^{-1/2})$ rather than simply $o_{\P}(n^{-1/2})$ by relying on boundedness. 

\begin{example}[Choose features correlated with the residual]\label{ex:correlated-basis}
Inspecting Equation~\eqref{eq:hal-grad} implies that
$|\nabla_j\widehat{R}(\hat{\beta}^{(m)})| \leq n^{-1} \lvert e^\top
\phi_j \rvert$, which suggests to avoid sampling features whose inner
product with the residuals after sampling other features is small. In other
words, our goal should be to sample features that are highly correlated with
the outcome, but minimally correlated with the current set of features under
consideration (for their inclusion will have minimal additional benefit in
improving the estimator). This heuristic is similar to what tree-based algorithms use to select optimal splits. 

\end{example}

\begin{example}[Drop sparse features]
Following the representation of Example~\ref{ex:correlated-basis},
if the residuals and features are bounded and the vector $\phi_j$ contains $o(n
r_n^2)$ nonzero terms, then this term is $o(r_n^2)$; by Corollary~\ref{thm:main-corollary},
their exclusion will still preserve the algorithm's rate. Such logic supports
the common heuristic of excluding features with few nonzero
entries~\citep{hejazi2020hal9001-joss, coyle2022hal9001-rpkg}, provided that the
cutoff is $o(\sqrt{n})$ when $r_n = n^{-1/4}$. However,
applying this rule indiscriminately may harm predictive performance near the
boundaries of $\P$, since it is liable to exclude main terms at the extrema of
the support.
\end{example}

\begin{example}[Drop high-order interactions]\label{ex:low-interactions}
Suppose the average of the features is bounded so that $\lvert S \rvert^{-1}
\sum_{j \in S} \phi_{ij}(w) \leq c < 1$. Then, by the AM-GM inequality,
\begin{equation*}
  \prod_{j  \in S} \phi_{ij} \leq \Big(\frac{1}{\lvert S \rvert}
    \sum_{j \in S} \phi_{ij}\Big)^{\lvert S \rvert} \leq
    c^{\lvert S \rvert} \ .
\end{equation*}
Then, applying Equation~\eqref{eq:hal-grad}, this exponential decay
implies, for a desired rate $r_n^2$, that interactions of order $\lvert S \rvert
\geq (1 + \epsilon) \lvert \log (r_n^2) \rvert / \log(1/c)$ can be dropped asymptotically for
any $\epsilon > 0$. For example, excluding interactions of order $\lvert S \rvert
\geq (\frac{1}{2} + \epsilon)\log n / \log(1/c) = O(\log n)$ preserves an overall rate of
$o_{\P}(n^{-1/4})$.
This yields a general rule of thumb: the number of interactions should scale with the order of magnitude of the sample size. 
\end{example}

\begin{example}[Drop high-order polynomial splines]
Suppose $\phi(x) \in [0,c]$ for $c < 1$. Similarly to the previous example, the
$k$\textsuperscript{th} power of $\phi_j$ will satisfy $| \nabla_j
\widehat{R}(\hat{\beta}^{(m)})|\leq \frac{1}{n}\sum_{i=1}^n \lvert e_i
\rvert \phi_{ij}^k  \lesssim c^k$. Any terms with $k \geq (\frac{1}{2}
+ \epsilon)\log_{1/c}(n)$, for any $\epsilon > 0$, can be dropped to preserve an overall rate of
$o_{\P}(n^{-1/4})$.
\end{example}

Broadly, these heuristics are applicable to any learning algorithm linear in
a set of features. Together, they provide rigorous justification for excluding
high-order interactions, polynomials, and sparse features, all of which can help improve the
computational complexity of performing optimization over loss functions to
obtain estimators based on such algorithm families. Hence, any of the above heuristics can
be used to construct a given RandomHAL algorithm with an improved time
complexity of $\omega(n^2)$ while preserving the desirable asymptotic convergence rate
of the original HAL estimator.

\section{Sampling features to improve time complexity to $O(dn\log n)$}\label{sec:computation}

Beyond simply producing a more parsimonious estimator, random subsampling can also
be exploited to speed up the gradient updates used to fit models of the form
$f_\beta(w) = \Phi(w)\beta$, which includes some tensor product spline models. Let
$\Phi \equiv \Phi(W)$ denote a random basis, and $\odot$ the element-wise
Hadamard matrix product. Suppose $T_n = O(\log(n))$ and that the sampled basis
admits a block decomposition
$\Phi = \begin{bmatrix}U_1 \odot F_1 & \ldots & U_{T_n} \odot F_{T_n}\end{bmatrix}$
where $U_t$ denotes a \textit{low-rank} matrix and
$F_t$ a matrix that admits an $O(n)$ matrix-vector multiplication. Then, the
matrix multiplications used to fit the approximate model using gradient
or coordinate descent will be $O(n\log n)$, faster than the standard $O(n m)$
(where often $m = O(n)$)~\citep{vandenberghe2004convex, Friedman2010}.

We describe how this works for an estimator based on a tensor product spline
model with a fixed interaction order. Generally, the strategy proceeds by letting $F_t$ denote a collection of indicator functions for the knot points and $U_t$ the functional component of each spline.
First, let $S$ denote the section of a given interaction, and $k$ the order of the
polynomial. Then, let $U_t(w) = \Big[\prod_{j\in S} (w_j - W_{ij})^k\Big]_{i=1}^{n_t}$. When expanded via the binomial theorem, each entry separates into a sum of $(k+1)^{|S|}$ monomial terms indexed by the multi-index $\mathbf{k} = (k_j)_{j \in S} \in \{0, \ldots, k\}^{|S|}$. By design, this admits the low-rank representation
\begin{equation*}
  \begin{bmatrix}
    \prod_{j \in S} \binom{k}{k_j} w_j^{k_j}
  \end{bmatrix}_{\mathbf{k} \in \{0, \ldots, k\}^{|S|}}
  \begin{bmatrix}
    \prod_{j \in S} (-W_{ij})^{k - k_j}
  \end{bmatrix}_{\mathbf{k} \in \{0, \ldots, k\}^{|S|},\, i=1}^{n_t} \ ,
\end{equation*}
where the left factor has $(k+1)^{|S|}$ columns and the right factor is a $(k+1)^{|S|} \times n_t$ matrix (collapsing to rank $1$ when $k = 0$). Do note that for this to be truly low rank, $|S|$ needs to be bounded, so this is not necessarily applicable to tensor product splines like RandomHAL with possible interaction order growing with $\log n$ (except for zeroth-order HAL where $U_t(w) = \mathbf{1}\mathbf{1}^\top$).

Second, let $F_t(w) =\begin{bmatrix} \1(w \in \mathcal{R}_1) & \ldots &\1(w \in
\mathcal{R}_{n_t}) \end{bmatrix}$ where $\mathcal{R}_1 \subset \ldots \subset
\mathcal{R}_{n_t}$.  This nested matrix, a simple instantiation of which is given in Figure \ref{fig:nested-matrix}, admits a fast matrix-vector multiplication
due to the recursive structure of its inner product:
\begin{equation*}
  \langle \1(w \in \mathcal{R}_i), v\rangle = \langle \1(w \in
  \mathcal{R}_{i-1}), v\rangle + \langle \1(w \in \mathcal{R}_{i} -
  \mathcal{R}_{i-1}), v\rangle \ .
\end{equation*}
Hence, if $v$ is of length $n$, the inner product can be computed in $O(n)$ by
summing the elements of $v$ sequentially and recording every sum that exhausts
the elements of a region. This is, for example, how one-dimensional smoothing
splines can be fit quickly---after sorting the data, the spline indicators form
a triangular matrix, so the entries of any output vector from a multiplication
consist merely of a cumulative sum \citep{reinsch1967smoothing}. Though interactions become less likely to be nested as their order increases, this issue can be mitigated by sampling basis functions in nested chains or prioritizing sampling lower-order interactions.

Finally, a convenient property of the Hadamard product $\odot$ is that it
preserves fast matrix multiplication with low-rank matrices. For a low-rank
matrix representable as $U = \sum_{i=1}^z x_i y_i^\top$ for some vectors $(x_i,
y_i)_{i=1}^z$ and an arbitrary matrix $F$, $(U \odot F)v = \sum_{i=1}^z
D_{x_i}F D_{y_i}v$, where the notation $D_u$ denotes a matrix with diagonal
vector $u$ and zero everywhere else. This representation allows us to exploit
Hadamard products of low-rank and ``nested'' matrices. Let block $t$ of the
partition of $\Phi$ contain basis functions of interaction $S$ and polynomial
order $k$. Then, letting $D^{(L,\mathbf{k})} = \operatorname{diag}\!\big(\prod_{j \in S} \binom{k}{k_j} W_{rj}^{k_j}\big)_{r=1}^n$ and $D^{(R,\mathbf{k})} = \operatorname{diag}\!\big(\prod_{j \in S} (-W_{ij})^{k - k_j}\big)_{i=1}^{n_t}$ (with $0^0 = 1$),
\begin{equation*}
    (U_t \odot F_t)v = \sum_{\mathbf{k} \in \{0, \ldots, k\}^{|S|}} D^{(L, \mathbf{k})} F_t(W)D^{(R, \mathbf{k})} v \ ,
\end{equation*}
which can be computed in $O(n)$ time due to the structure of the diagonal
matrices if $k$ and $|S|$ are bounded. Hence, if $T_n = O(\log n)$, computing the entire $\Phi(W)v$ will be
$O(dn\log n)$, since the bottleneck will be sorting the data to construct
partitions. This gives the time complexity of a single gradient (or coordinate) update, which will be repeated until convergence (supposing finite iterates). Given this rate, our construction thereby extends the computational convenience of
tree-based methods to random tensor product spline
models~\citep{breiman1984classification}.

\begin{figure}[H]
\begin{equation*}
    \begin{bmatrix}
        0 & 1 & 1 & 1 \\
        0 & 0 & 0 & 1 \\
        1 & 1 & 1 & 1 \\
        0 & 0 & 1 & 1 \\
    \end{bmatrix}
\end{equation*}
\caption{Example of a $4 \times 4$ ``nested'' matrix.}\label{fig:nested-matrix}
\end{figure}

\section{Numerical experiments}\label{sec:sim}

\subsection{Motivation: doubly-robust estimation of average treatment effects}

In the study of causal machine learning, which includes study of doubly-robust
asymptotically semi-parametric efficient estimators of statistical target
parameters arising in causal inference~\citep{van2011targeted}, achieving a
suitably fast rate $r_n$ for the estimation of nuisance parameters is
imperative for robust estimation and valid inference. As an example, consider
estimation of the statistical functional that, under conditions, identifies the
average treatment effect (ATE), for some treatment variable $A$. Suppose we
observe independent and identically distributed data units $O = (W, A, Y)$. The
ATE functional may be expressed $\psi = \E[\mu(1, W) - \mu(0, W)]$, where
$\mu(a, W) \coloneqq \E[Y \mid A = a, W]$. To construct an efficient estimator
of $\psi$, it is common to solve its efficient influence function estimating
equation:
\begin{equation*}
  \frac{1}{n}\sum_{i=1}^n \mu(1, W_i) - \mu(0, W_i) + \frac{2A_i-1}{\pi(A_i,
  W_i)}\Big(Y_i - \mu(A_i, W_i) \Big) - \psi = 0 \ .
\end{equation*}
Here, the outcome regression is $\mu(a, W)$, defined above, and the
propensity score is $\pi(a, W) = \P(A = a \mid W)$. Solving this estimating
equation requires first obtaining initial estimates for the nuisance parameters
$\mu$ and $\pi$. Obtaining such initial estimators of $\mu$ and $\pi$ via
standard regression or statistical machine learning techniques, and then
solving directly, produces the one-step
estimator~\citep{pfanzagl1985contributions, van2011targeted, Chernozhukov2018}.
This estimator is ``rate doubly-robust'': efficiency and asymptotic normality
are achieved if $\lVert \hat{\mu} - \mu\rVert \lVert \hat{\pi} - \pi \rVert =
o_{\P}(n^{-1/2})$. Hence, a commonly desired rate for a particular function
estimator is $o_{\P}(n^{-1/4})$. Similarly, a doubly-robust estimator (the
``DR-Learner'') of the conditional average treatment effect (CATE) function,
$\psi(v) = \E[\mu(1, W) - \mu(0, W) \mid V=v]$, for $V \subset W$
is constructed by regressing pseudo-outcomes based on the efficient influence
function on conditioning variables $V$~\citep{van2005statistical,
kennedy2023towards}.

In our simulation experiments, we study the proposed RandomHAL estimator for
estimation of the ATE and, separately, of the CATE. Simulation \#1 compares
RandomHAL with a standard HAL estimator for learning $\mu$ and $\pi$ in a
setting where fitting models for both nuisance parameters is tractable. In
Simulation \#2, we consider one-step estimation of the ATE and construction of
the DR-learner for the CATE, both using RandomHAL; we evaluate these estimators
in a setting with too many covariates for fitting a standard HAL estimator to
be tractable. Both experiments share a common data-generating process, where
we let $W = (V, V')$:
\begin{align}\label{eq:dgp}
    V &\sim \text{U}(0,1) \quad \text{and} \quad
    V_1', \ldots, V_d' \sim \mathcal{C}_{0.05} (\text{U}(-1,1), \ldots, \text{U}(-1,1))\nonumber\\
    A &\sim \text{Bernoulli}(\text{expit}[h_b(V')])\\
    Y &\sim \text{Normal}(0.5A\sin(0.7 \pi V)^3 + h_b(V'), 1)\nonumber
\end{align}
Here $\mathcal{C}_{\rho}$ denotes a Gaussian copula with covariance matrix
whose entries are 1 on diagonal elements and $\rho$ on off-diagonal elements,
and $h_b(V') = b^{-1/2}\sum_{j=1}^b\sin(0.5\pi V_j')$. All numerical experiments
were run with $B=500$ replicates and conducted in version 1.11.3 of the Julia
programming language for numerical computing~\citep{Bezanson2017}.

Across numerical experiments, we compare both zeroth-order (indicator spline basis)
and first-order (linear spline basis) HAL to corresponding RandomHAL estimators that
cap interactions according to
Example~\ref{ex:low-interactions}.
We compare three sampling strategies: sampling uniformly, sampling the
treatment main term $A$ followed by uniform sampling of all other basis
functions, and sampling with probability decaying exponentially with the order
of the interaction.

\subsection{Simulation \#1: Comparing RandomHAL to HAL}

In this experiment, units are drawn from the data-generating process of
Equation~\eqref{eq:dgp} with $d = 4$ and $b = 2$: a small
enough number of covariates for the original HAL to be tractable to fit, but a
large enough number such that our RandomHAL estimator could be a reasonable
choice. Figure~\ref{fig:small_MSE} demonstrates that regardless of
the sampling strategy chosen, all comparators achieve approximately identical
MSE to the full HAL algorithm. Estimators constructed
using first-order smoothness converge in MSE slightly faster than
their zeroth-order counterparts, matching theoretical
expectations based on the higher-order smoothness properties for the HAL family of
estimators~\citep{vanderLaan2017}. Figure~\ref{fig:small_time} demonstrates that
RandomHAL provides a significant reduction in training time compared to HAL---a
2-fold to 6-fold reduction at $n=1600$, though this varies with the structure
of the underlying learning problem.

In Figure~\ref{fig:small_onestep},
when the HAL and RandomHAL estimators are used to obtain initial estimates of the
nuisance parameters (the outcome mechanism and propensity score) of a one-step
estimator of the ATE functional, we find that all sampling strategies yielded
bias converging to zero, and 95\% Wald-style confidence intervals with coverage
approaching the nominal rate. Here, the RandomHAL estimator slightly
outperformed the standard variant in both bias and MSE. Further, examination of
the scaled bias and scaled MSE demonstrate that the estimator achieves the
$\sqrt{n}$-convergence rate necessary for valid inference in this setting.
Similarly, in
Figure~\ref{fig:small_cate},
when these estimators were used to estimate the nuisance components of the
DR-Learner of the CATE, all comparators achieved nearly identical performance
in terms of out-of-sample MSE. Figure~\ref{fig:small_cate_preds}
depicts the average CATE estimate distributed around the underlying truth,
with lower bias in the center of the distribution of the conditioning covariate
compared to in the tails.

\makeatletter
\@ifclassloaded{biometrika}{
\begin{figure}[H]
  \centering
  \includegraphics[width=0.98\linewidth]{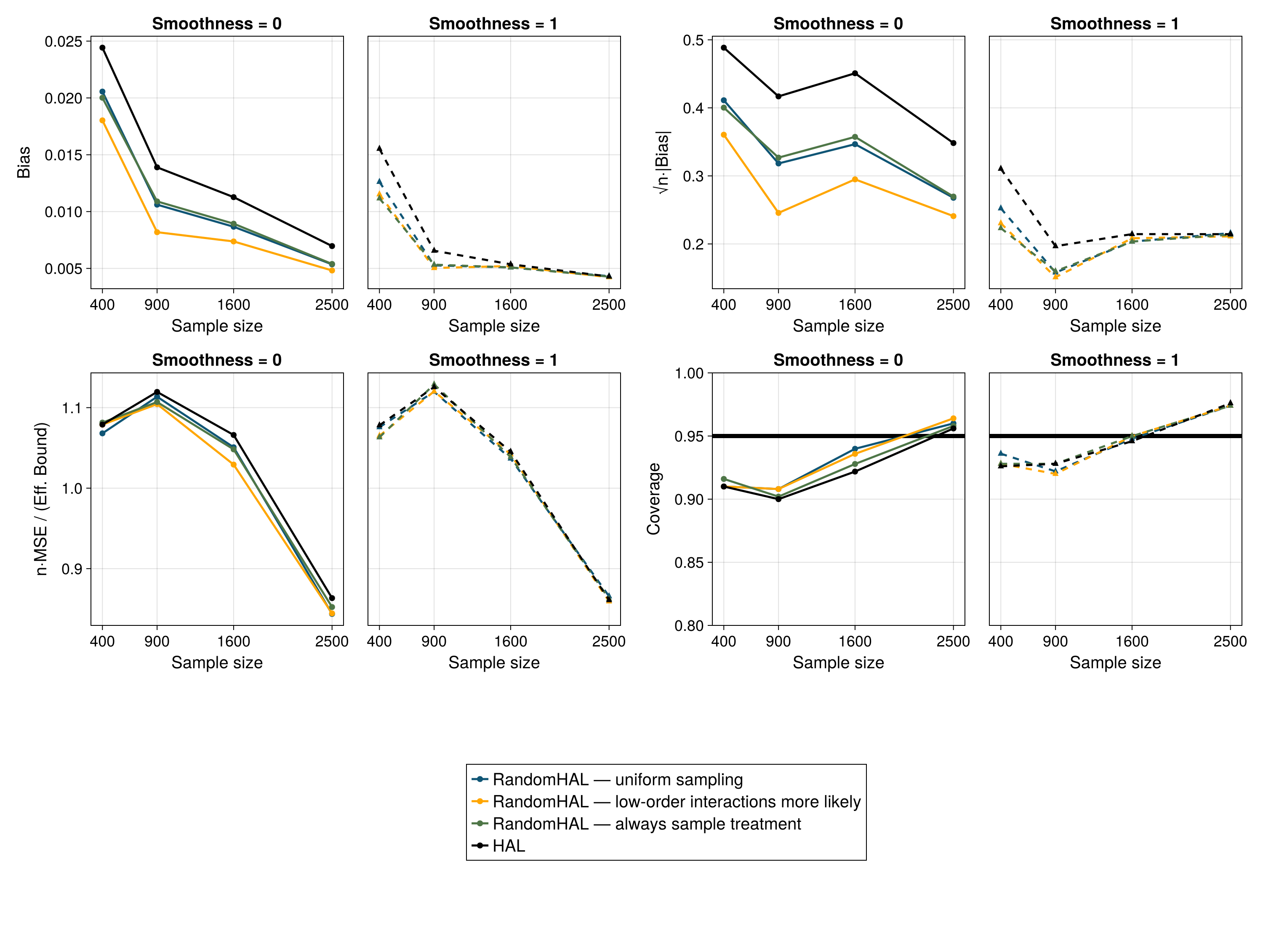}
  \caption{Performance of one-step estimators for ATE estimation using HAL and
    RandomHAL for nuisance estimation, on a simulation with
    $d = 4$ and $b = 2$.}
  \label{fig:small_onestep}
\end{figure}

\begin{figure}[H]
  \centering
  \begin{minipage}[t]{0.45\linewidth}
    \centering
    \includegraphics[width=\linewidth]{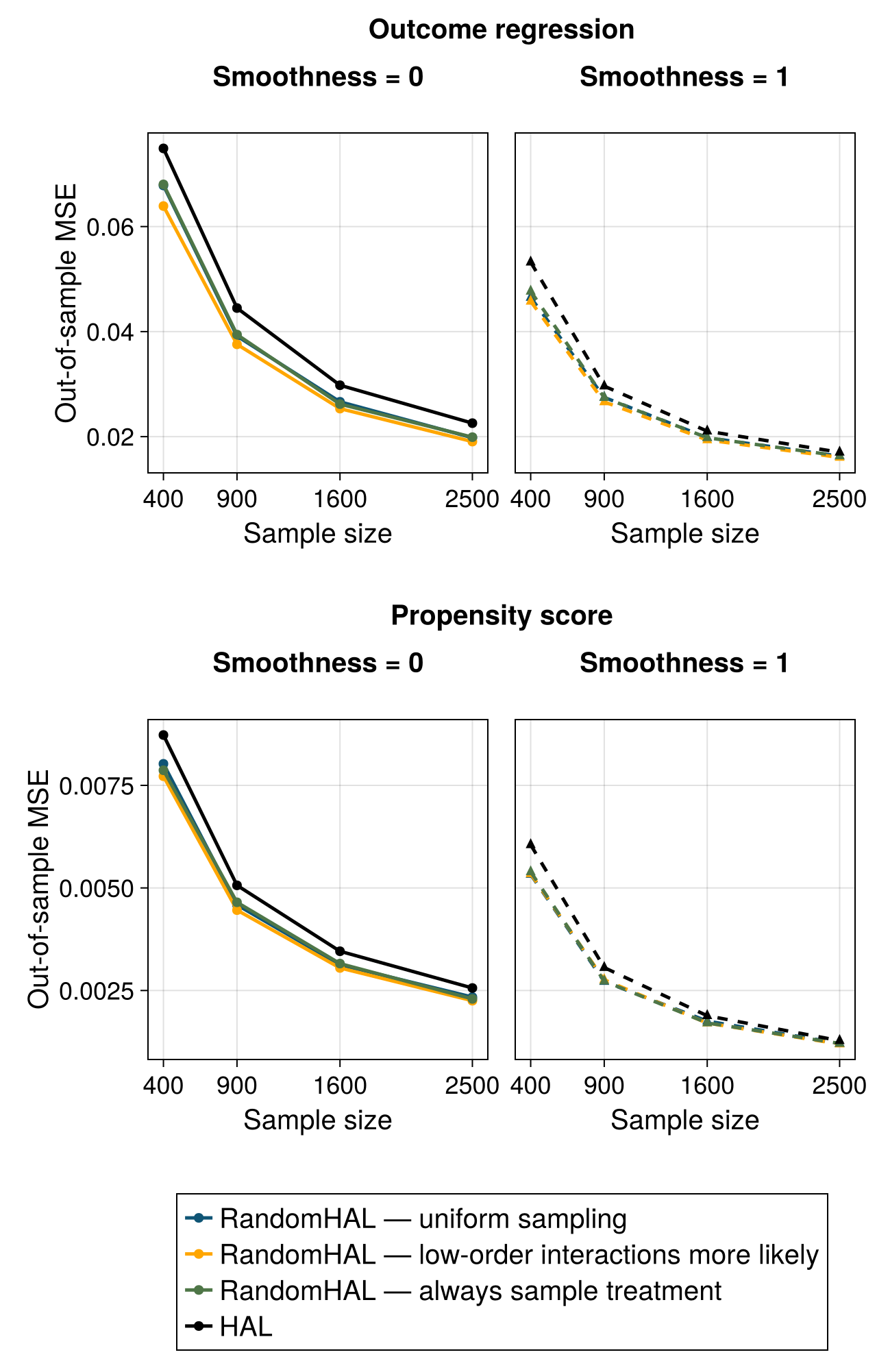}
    \caption{Comparison of out-of-sample mean-squared error from a simulation
      with $d = 4$ and $b = 2$ between HAL and various RandomHAL sampling
      choices.}
    \label{fig:small_MSE}
  \end{minipage}
  \hfill
  \begin{minipage}[t]{0.45\linewidth}
    \centering
    \includegraphics[width=\linewidth]{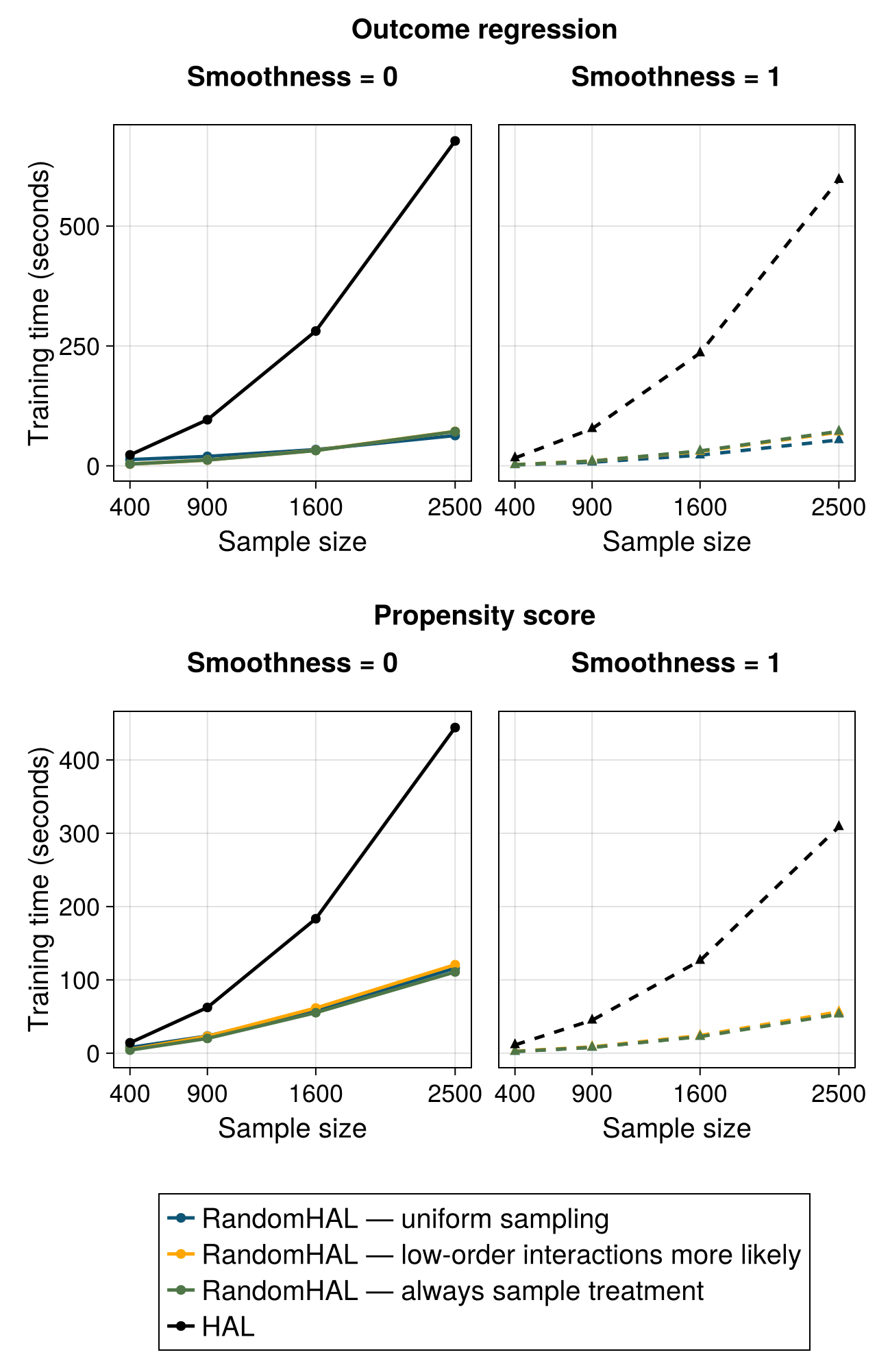}
    \caption{Training time comparison between HAL and RandomHAL, on a
    simulation with $d = 4$ and $b = 2$.}
    \label{fig:small_time}
  \end{minipage}
\end{figure}

\begin{figure}[H]
  \centering
  \includegraphics[width=0.75\linewidth]{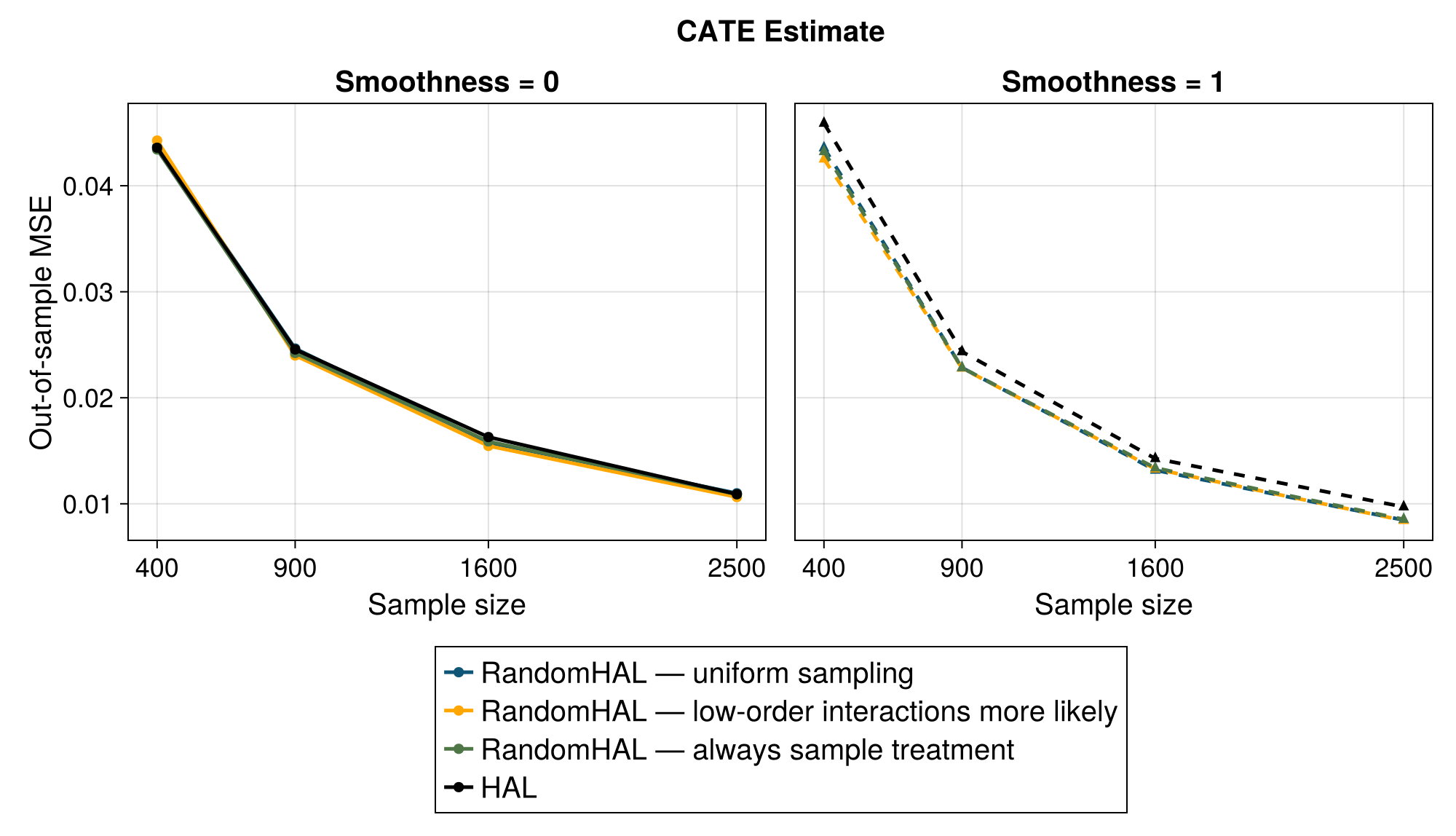}
  \caption{Performance of DR-learner for CATE estimation using HAL and
  RandomHAL for nuisance estimation, on a simulation with $d = 4$ and $b = 2$.}
  \label{fig:small_cate}
\end{figure}

\begin{figure}[H]
  \centering
  \includegraphics[width=0.75\linewidth]{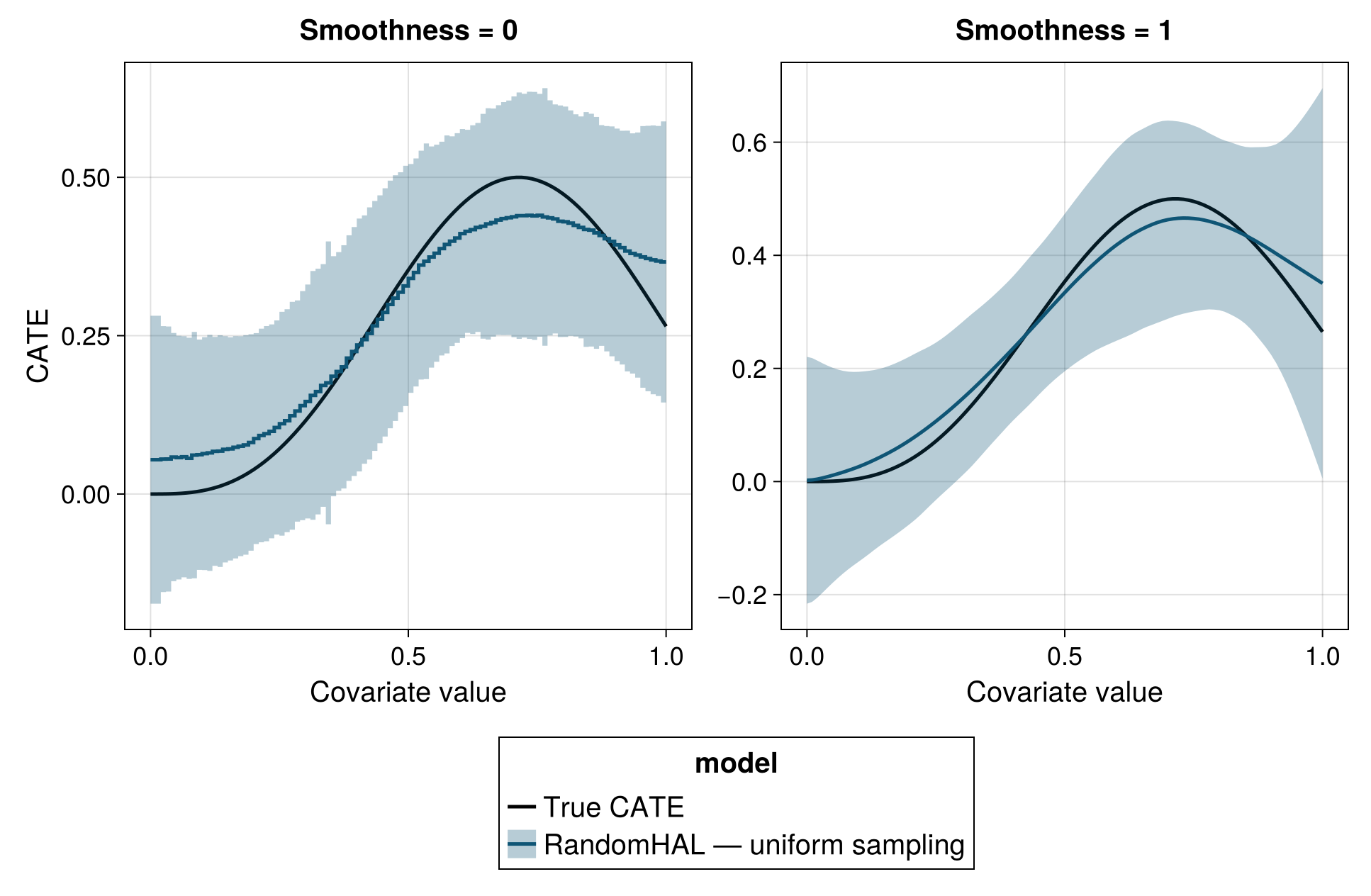}
  \caption{Illustration of mean CATE predictions from RandomHAL with Monte
  Carlo 95\% confidence intervals across covariate $V$ on a simulation with
  $d = 4$ and $b = 2$.}
  \label{fig:small_cate_preds}
\end{figure}
}{

\begin{figure}[H]
  \centering
  \begin{minipage}[t]{0.45\linewidth}
    \centering
    \includegraphics[width=\linewidth]{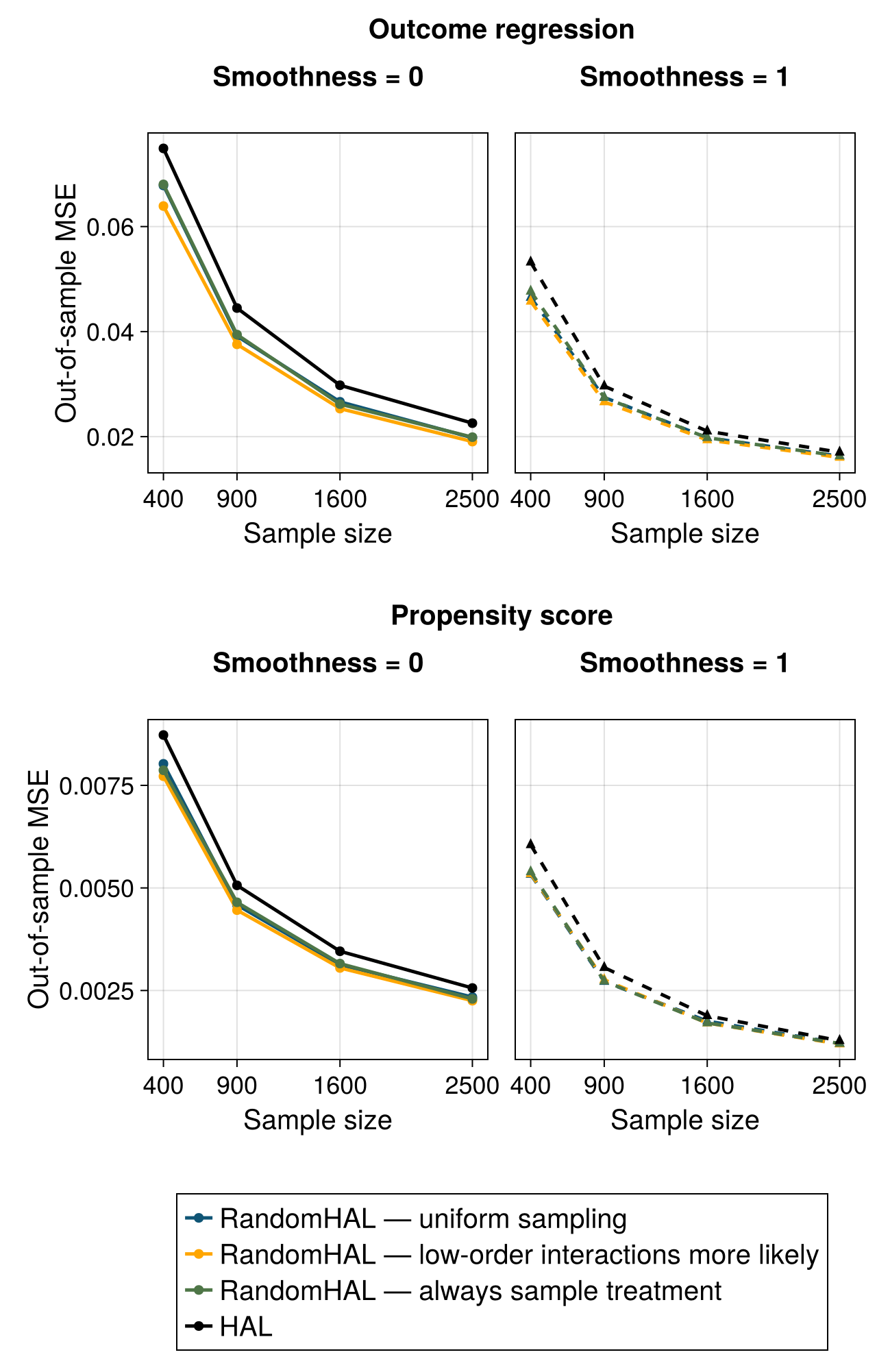}
    \caption{Comparison of out-of-sample mean-squared error from a simulation
      with $d = 4$ and $b = 2$ between HAL and various RandomHAL sampling
      choices.}
    \label{fig:small_MSE}
  \end{minipage}
  \hfill
  \begin{minipage}[t]{0.45\linewidth}
    \centering
    \includegraphics[width=\linewidth]{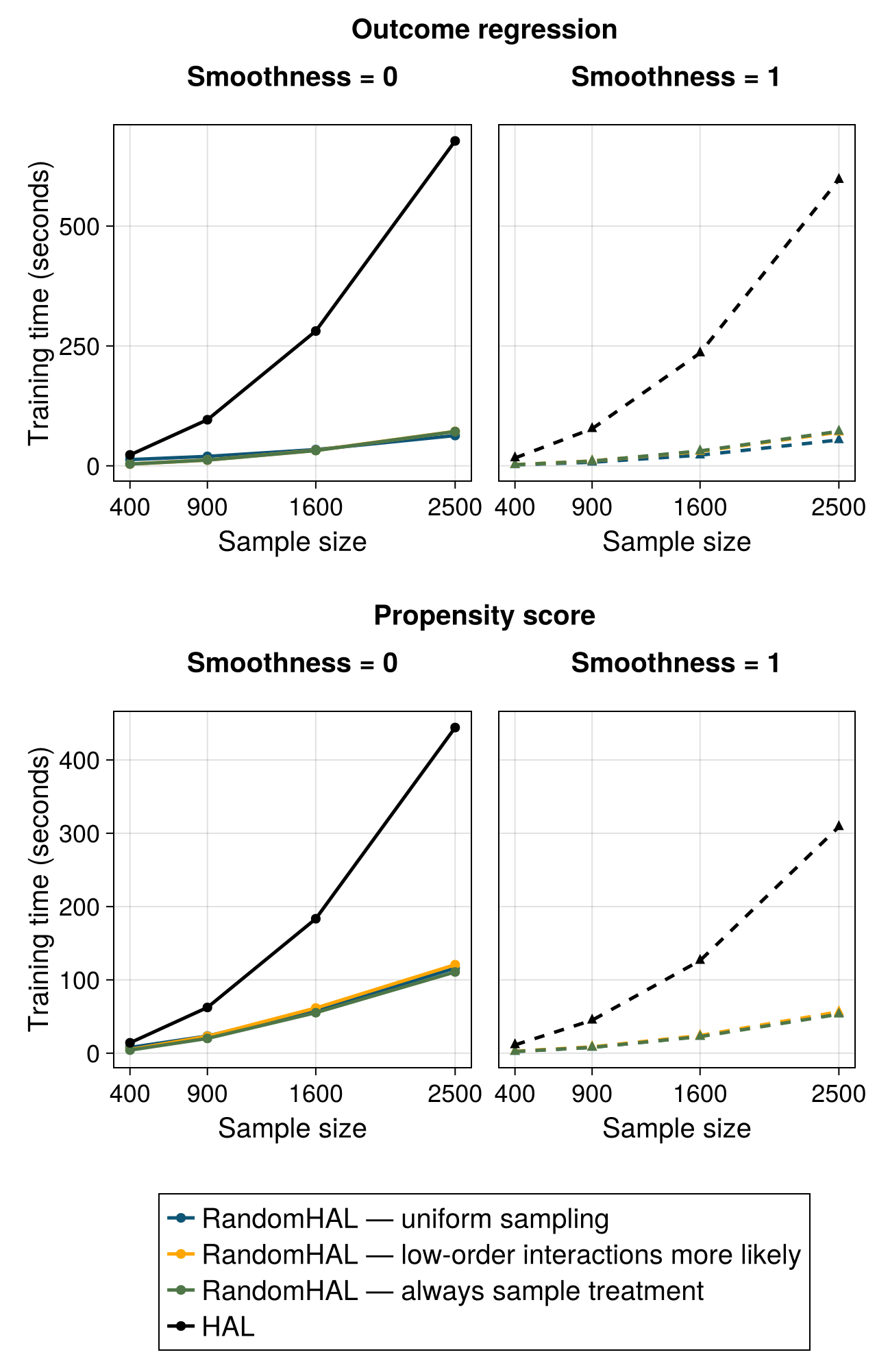}
    \caption{Training time comparison between HAL and RandomHAL, on a
    simulation with $d = 4$ and $b = 2$.}
    \label{fig:small_time}
  \end{minipage}
\end{figure}

\begin{figure}[H]
  \centering
  \includegraphics[width=0.75\linewidth]{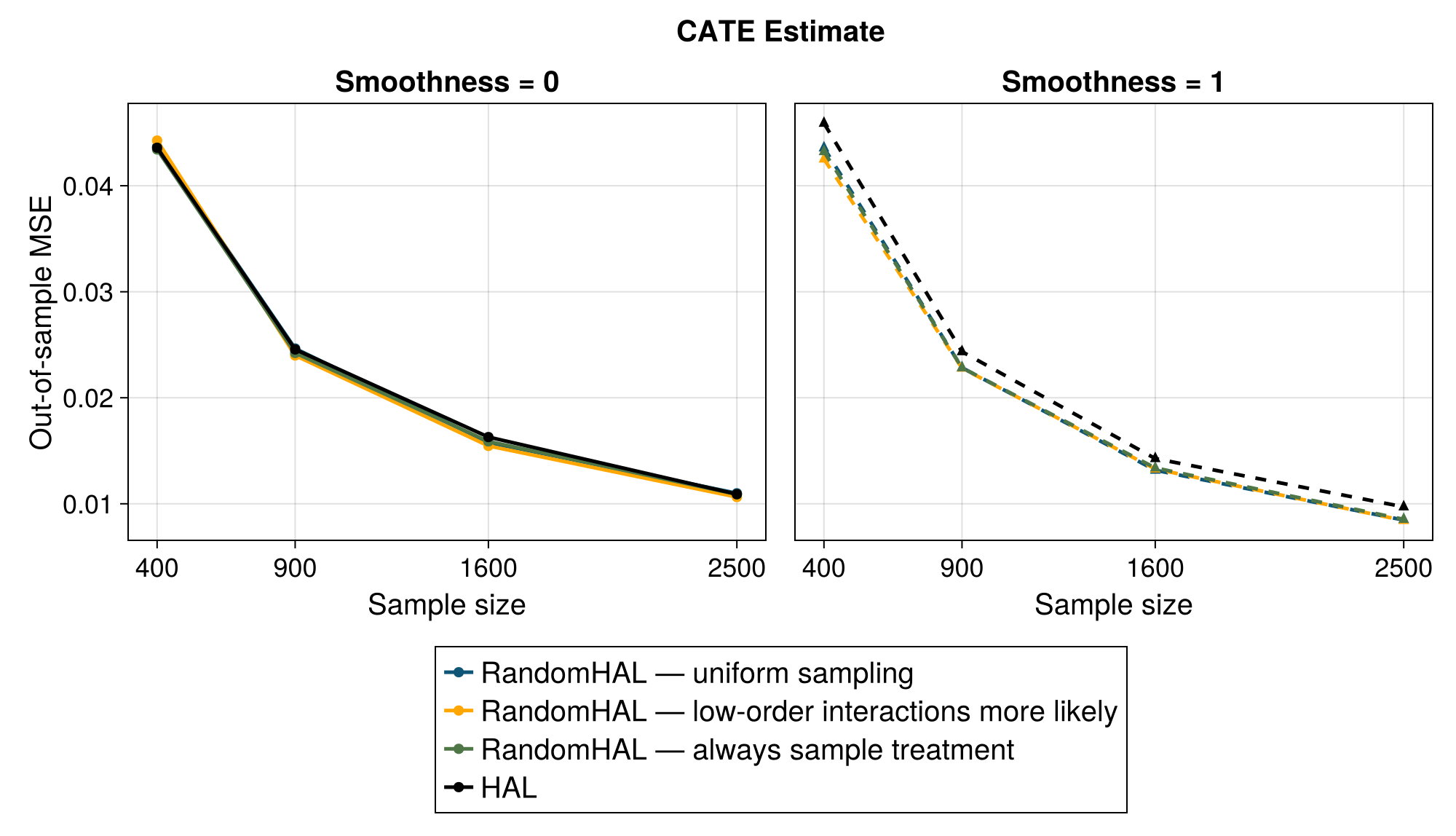}
  \caption{Performance of DR-learner for CATE estimation using HAL and
  RandomHAL for nuisance estimation, on a simulation with $d = 4$ and $b = 2$.}
  \label{fig:small_cate}
\end{figure}

\begin{figure}[H]
  \centering
  \includegraphics[width=0.75\linewidth]{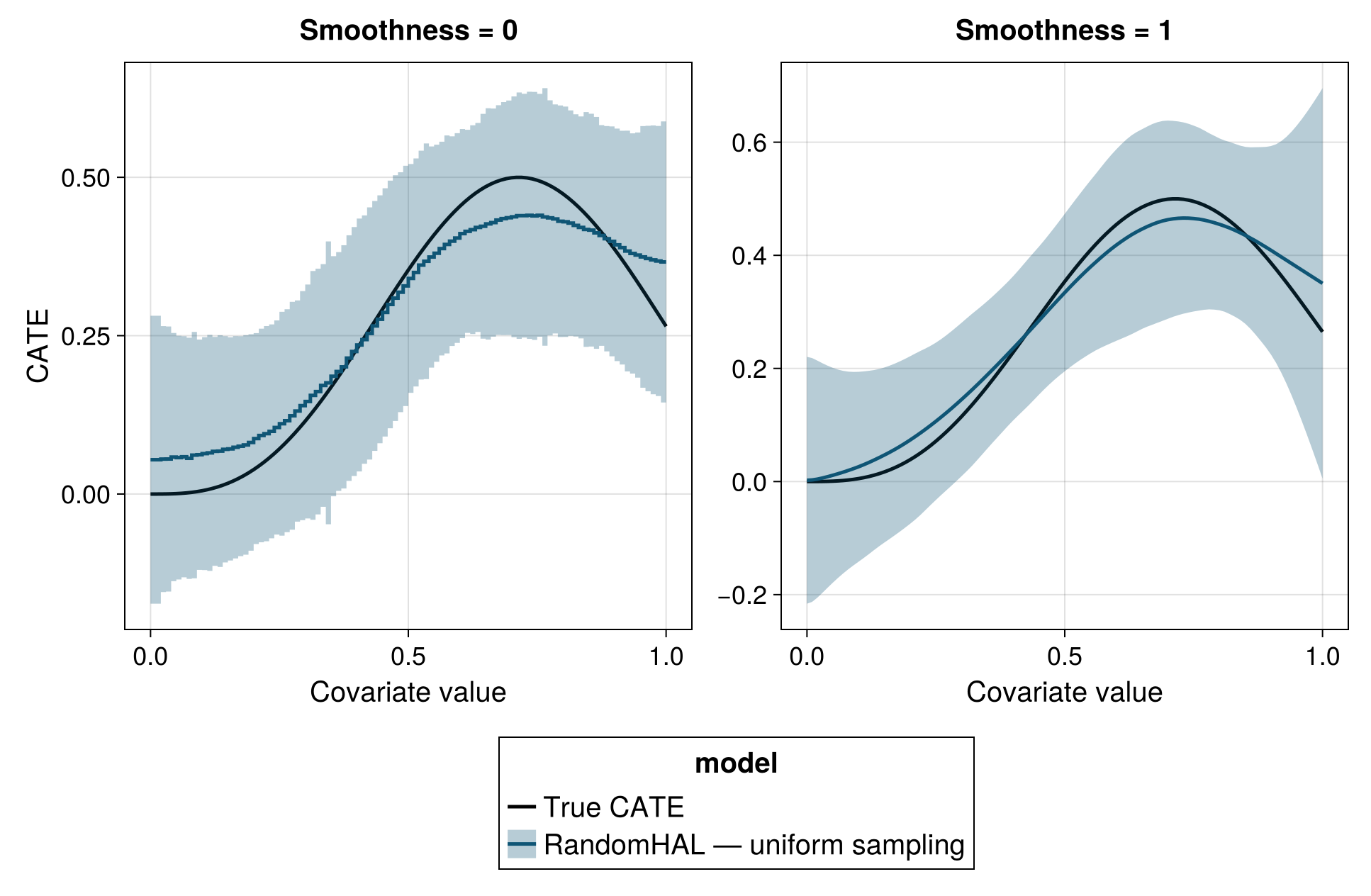}
  \caption{Illustration of mean CATE predictions from RandomHAL with Monte
  Carlo 95\% confidence intervals across covariate $V$ on a simulation with
  $d = 4$ and $b = 2$.}
  \label{fig:small_cate_preds}
\end{figure}

\begin{figure}[H]
  \centering
  \includegraphics[width=0.95\linewidth]{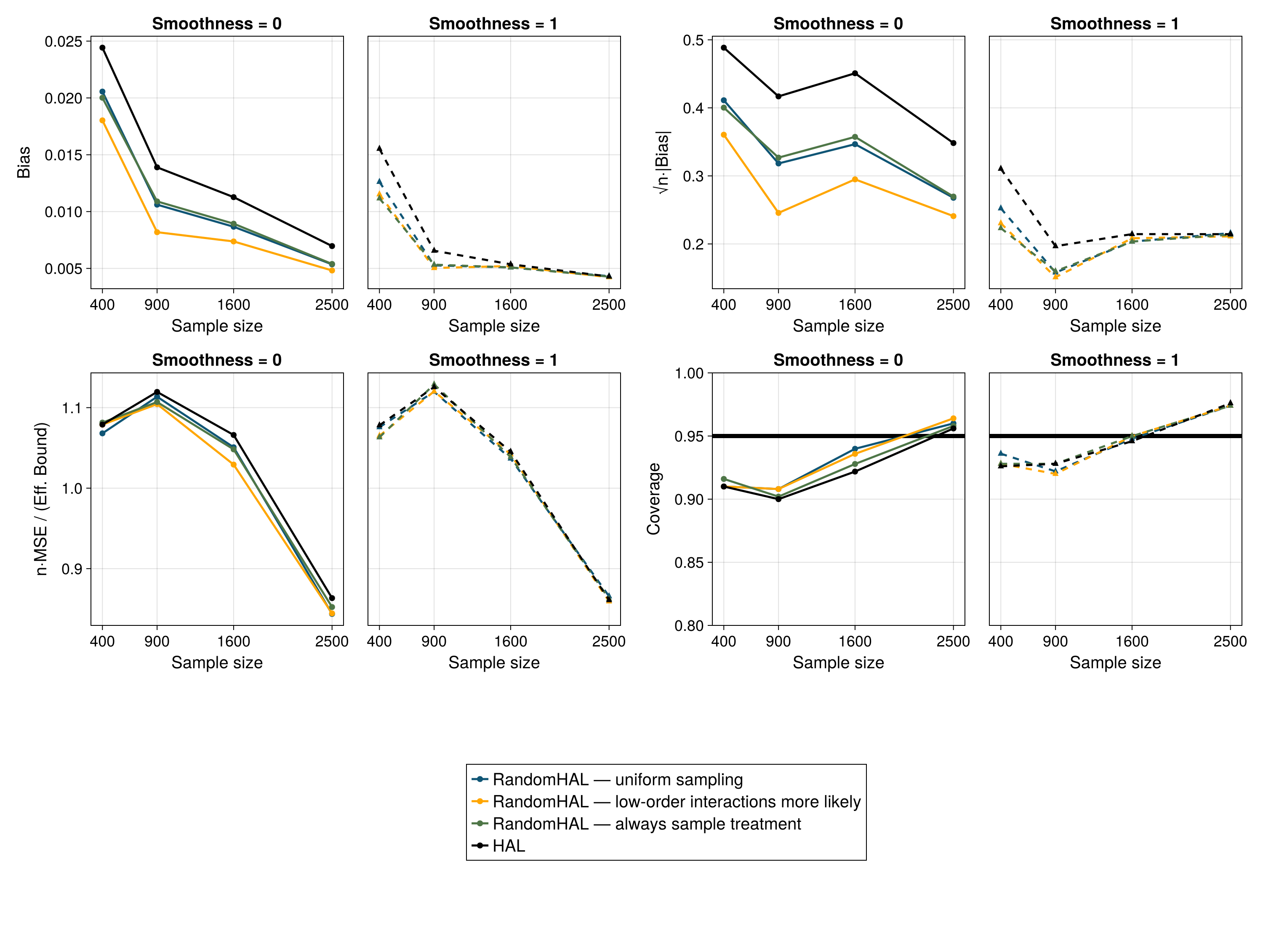}
  \caption{Performance of one-step estimators for ATE estimation using HAL and
    RandomHAL for nuisance estimation, on a simulation with
    $d = 4$ and $b = 2$.}
  \label{fig:small_onestep}
\end{figure}
}
\makeatother

\subsection{Simulation \#2: Evaluating RandomHAL in moderate dimensions}

In this experiment, units are drawn from the data-generating process of
Equation~\eqref{eq:dgp} with $d = 40$ and $b = 4$: a scenario
in which there are too many covariates for the standard HAL estimator to be
fitted, motivating application of our proposed RandomHAL estimator. As shown in
Figure~\ref{fig:large_MSE}, using RandomHAL to obtain initial estimates of the
outcome mechanism and propensity score yielded results similar to those
obtained in Simulation \#1, with preferential sampling of low-order
interactions achieving slightly lower MSE at smaller sample sizes. Echoing
results observed in the previously described experiments, estimators that took
advantage of first-order smoothness were found to converge slightly faster than
those that did not. Figure~\ref{fig:large_time} shows the average time taken to
train each RandomHAL estimator; simpler sampling schemes like uniform sampling
were found to slightly reduce training times at larger sample sizes.

Figure~\ref{fig:large_onestep}
displays results from using RandomHAL to obtain initial estimates of nuisance
parameters to construct a one-step estimator of the ATE. The RandomHAL estimators again achieved performance similar to one
another, with bias shrinking to zero and 95\% Wald-style confidence intervals
achieving roughly nominal coverage. The scaled bias and MSE also shrank or
remained stable with sample size, indicating convergence of the one-step
estimator at the expected $\sqrt{n}$-rate. When applied to CATE
estimation, results shown in Figure~\ref{fig:large_cate} indicate
the out-of-sample MSE of each RandomHAL estimator also rapidly decreased,
demonstrating the approach's ability to estimate heterogeneous treatment effects even in
the presence of many potential confounders of the treatment--outcome
relationship. Figure~\ref{fig:large_cate_preds}
depicts how the average CATE estimate is distributed around the underlying
truth, with less biased estimates in the center of the distribution of the
conditioning covariate as compared to in the tails.

\makeatletter
\@ifclassloaded{biometrika}{
Overall, we found that RandomHAL was computationally tractable in moderately sized datasets. It achieved low MSE for learning nuisance parameters, and appeared to preserve the statistical properties needed for asymptotically valid inference even in finite samples. Thus, we can expect RandomHAL to serve as a reasonably effective nuisance learning algorithm in problems that require nuisance learners to converge quickly to the true underlying function.

\begin{figure}[H]
  \centering
  \begin{minipage}[t]{0.48\linewidth}
    \centering
    \includegraphics[width=\linewidth]{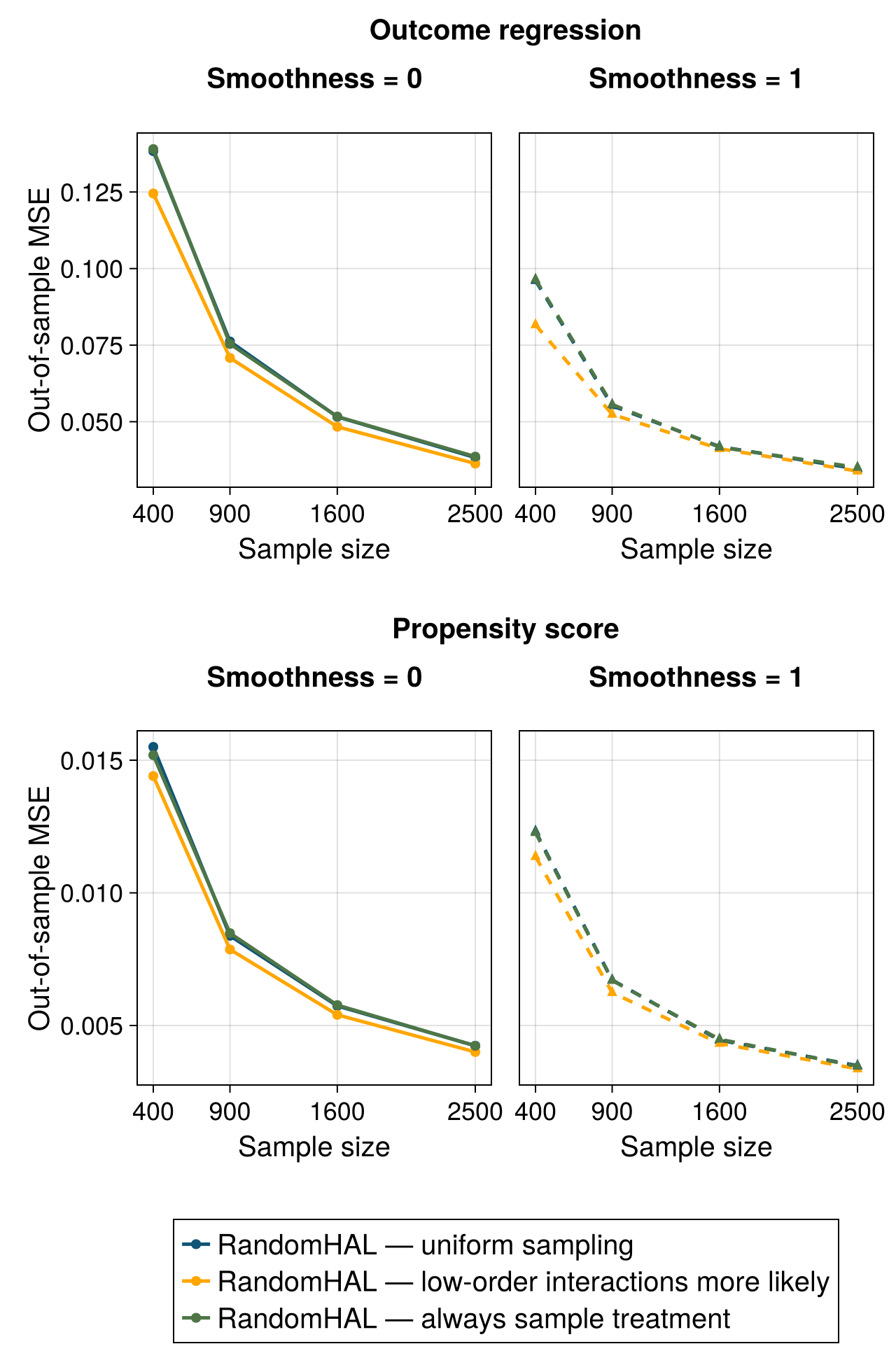}
    \caption{Out-of-sample mean-squared error from a simulation with $d = 40$ and
      $b = 4$ for various RandomHAL sampling choices.}
    \label{fig:large_MSE}
  \end{minipage}
  \hfill
  \begin{minipage}[t]{0.48\linewidth}
    \centering
    \includegraphics[width=\linewidth]{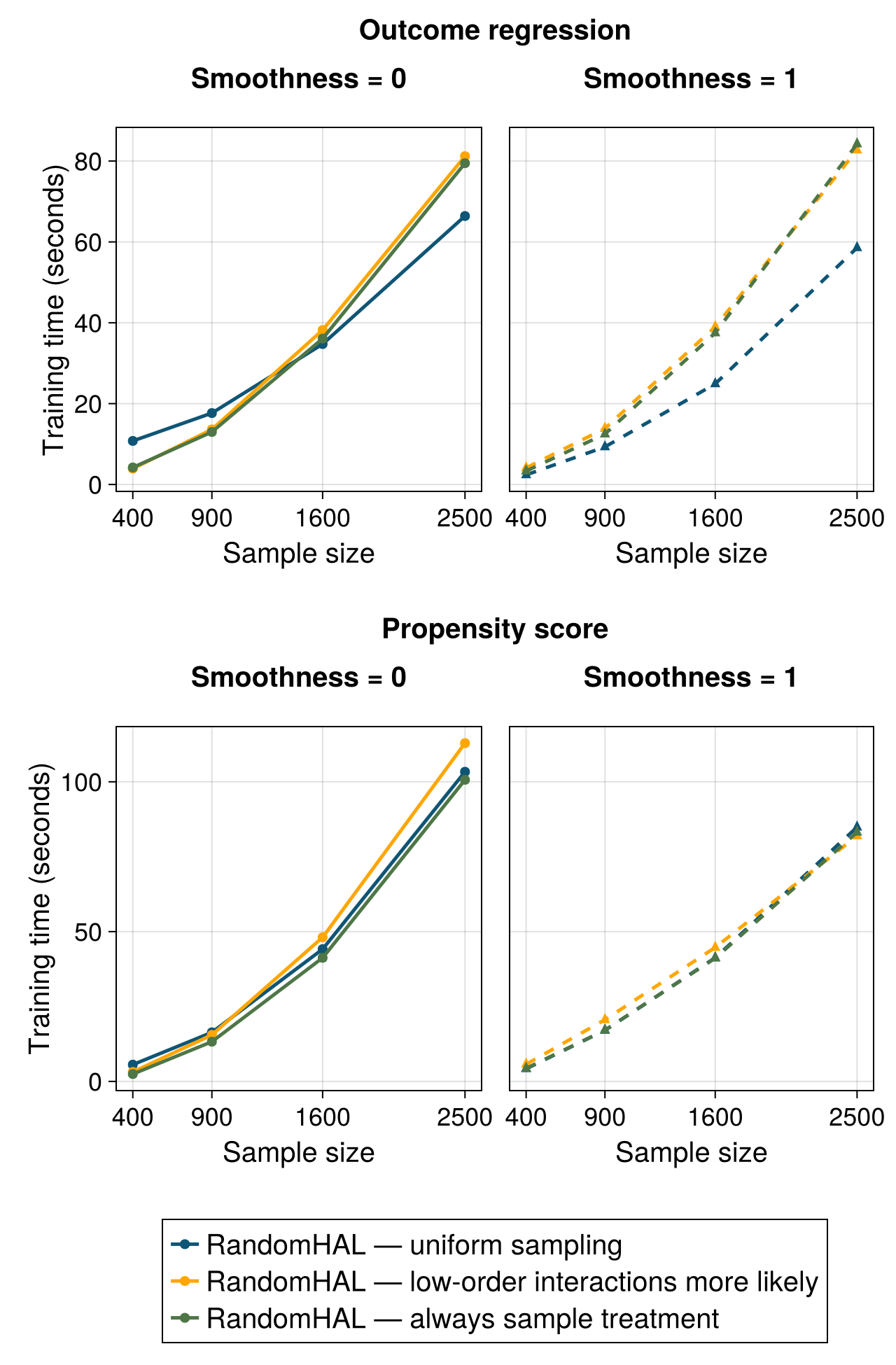}
    \caption{Training time comparison of RandomHAL on a simulation with $d = 40$
      and $b = 4$.}
    \label{fig:large_time}
  \end{minipage}
\end{figure}

\begin{figure}[H]
  \centering
  \includegraphics[width=0.75\linewidth]{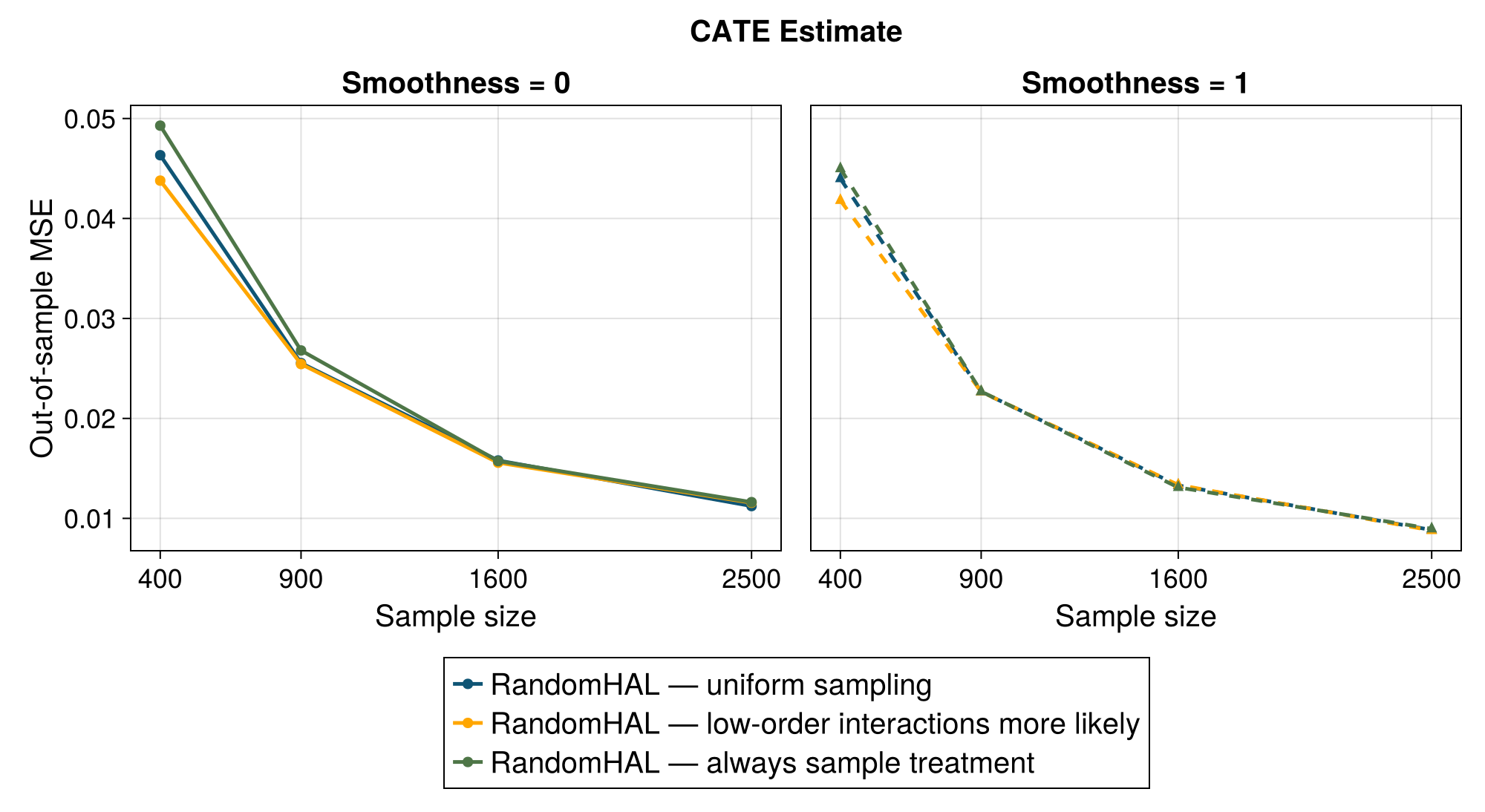}
  \caption{Performance of DR-learner for CATE estimation using RandomHAL for
    nuisance estimation, on a simulation with $d = 40$ and $b = 4$.}
  \label{fig:large_cate}
\end{figure}

\begin{figure}[H]
  \centering
  \includegraphics[width=0.75\linewidth]{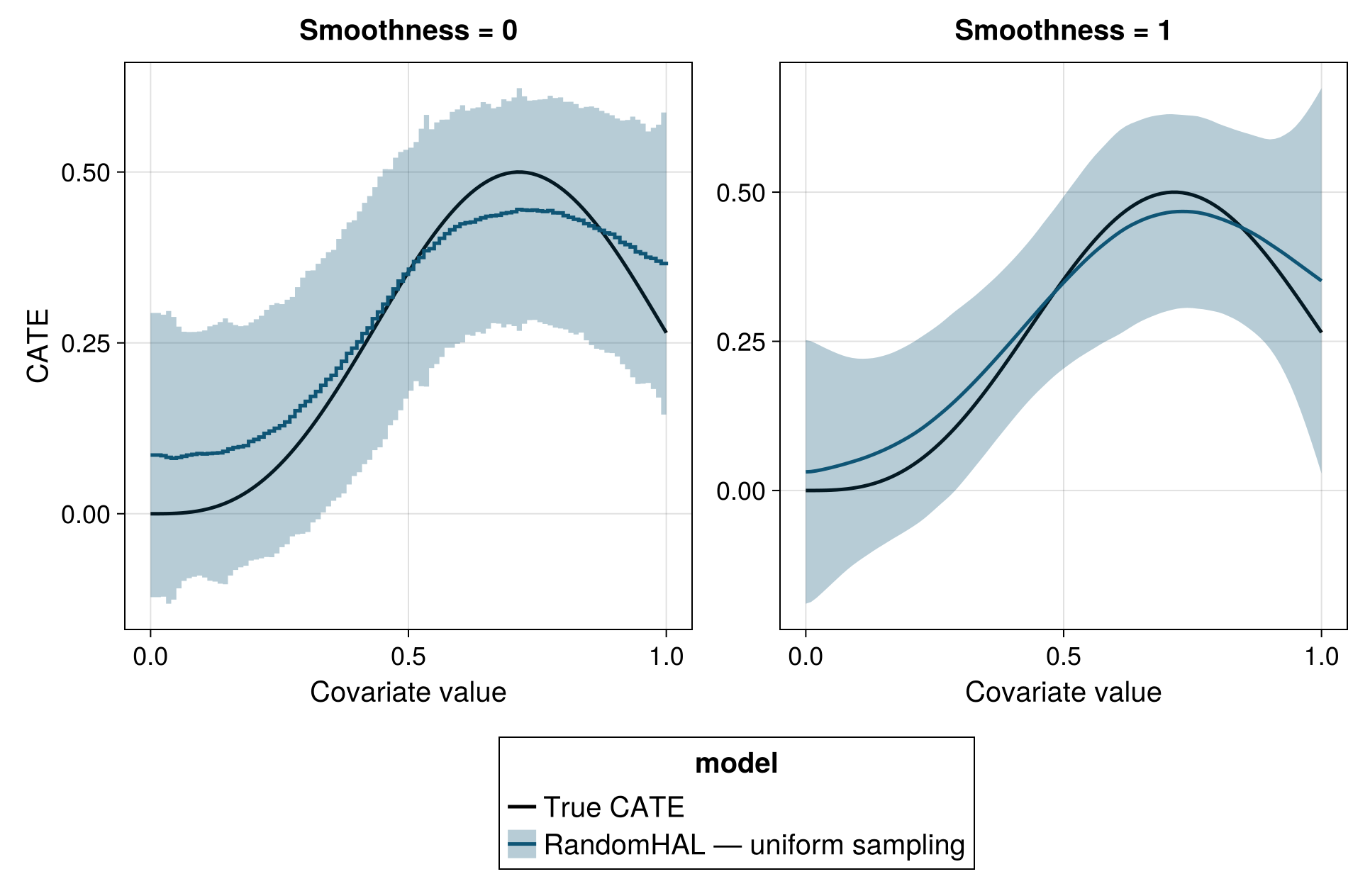}
  \caption{Illustration of mean CATE predictions from RandomHAL with Monte Carlo 95\% confidence intervals across
    covariate $V$ on a simulation with $d = 40$ and $b = 4$.}
  \label{fig:large_cate_preds}
\end{figure}

\begin{figure}[H]
  \centering
  \includegraphics[width=0.95\linewidth]{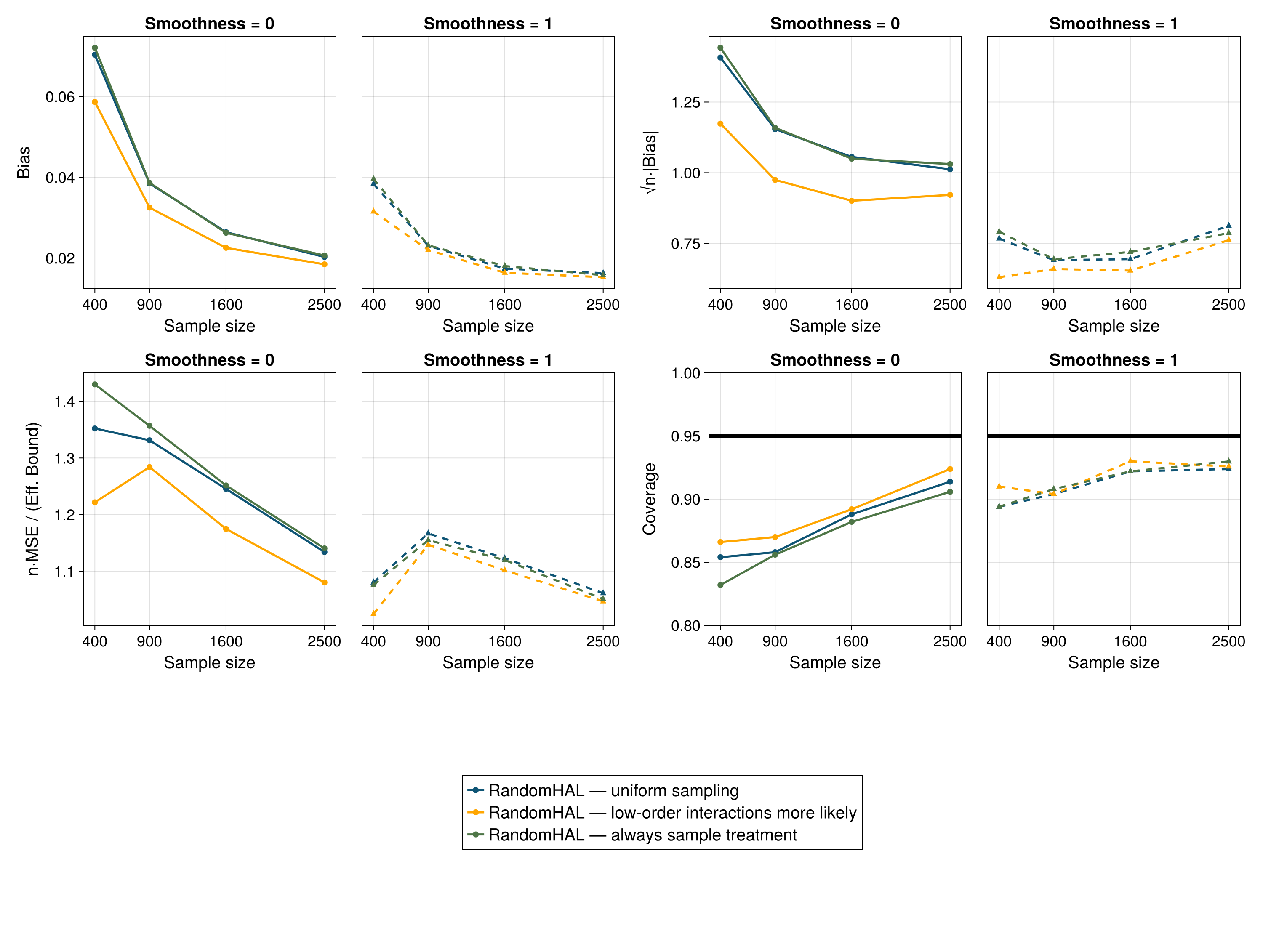}
  \caption{Performance of one-step estimators for ATE estimation using
    RandomHAL for nuisance estimation, on a simulation with $d = 40$ and
    $b = 4$.}
  \label{fig:large_onestep}
\end{figure}
}{
\begin{figure}[H]
  \centering
  \includegraphics[width=0.95\linewidth]{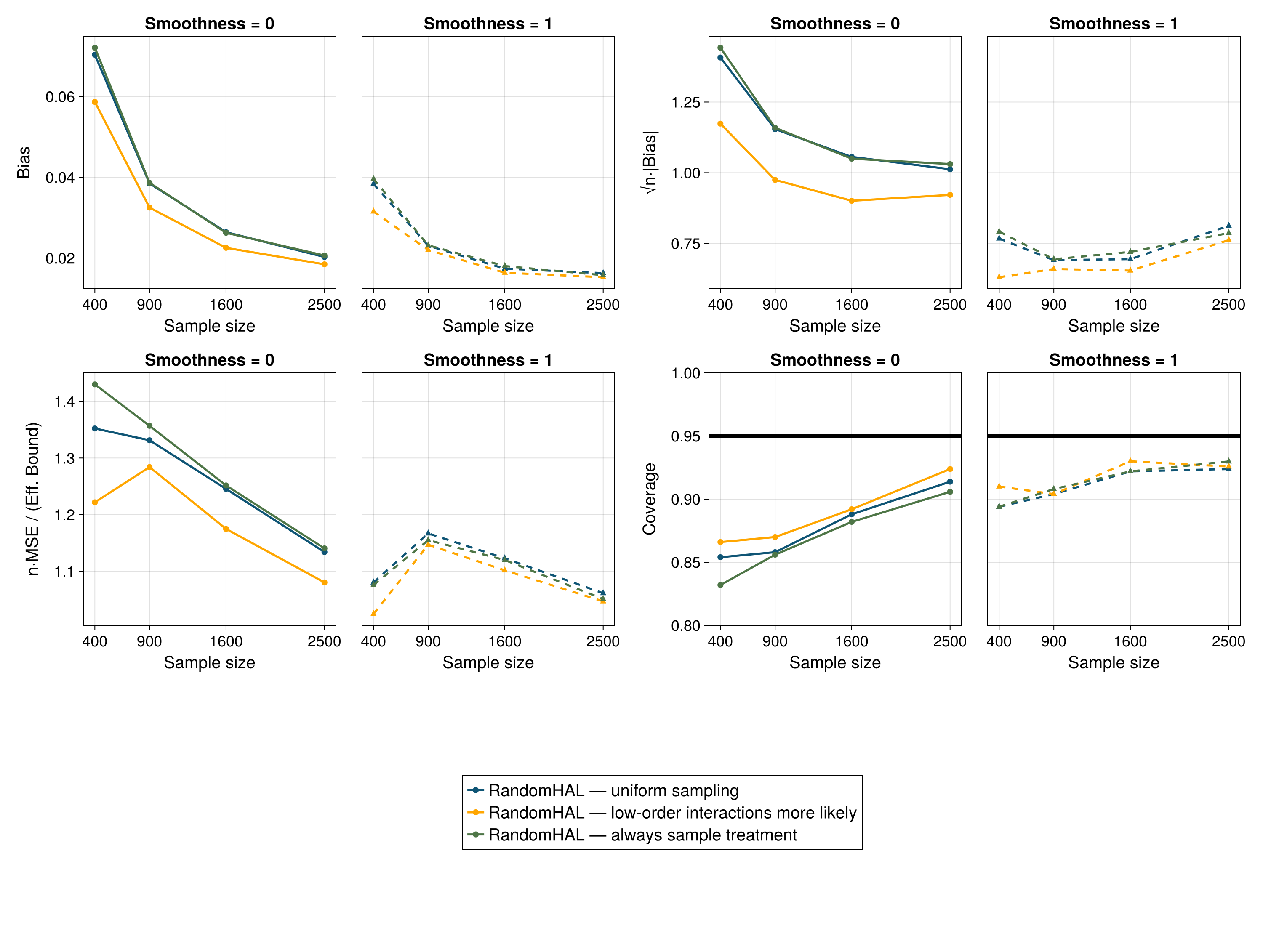}
  \caption{Performance of one-step estimators for ATE estimation using
    RandomHAL for nuisance estimation, on a simulation with $d = 40$ and
    $b = 4$.}
  \label{fig:large_onestep}
\end{figure}

\begin{figure}[H]
  \centering
  \begin{minipage}[t]{0.48\linewidth}
    \centering
    \includegraphics[width=\linewidth]{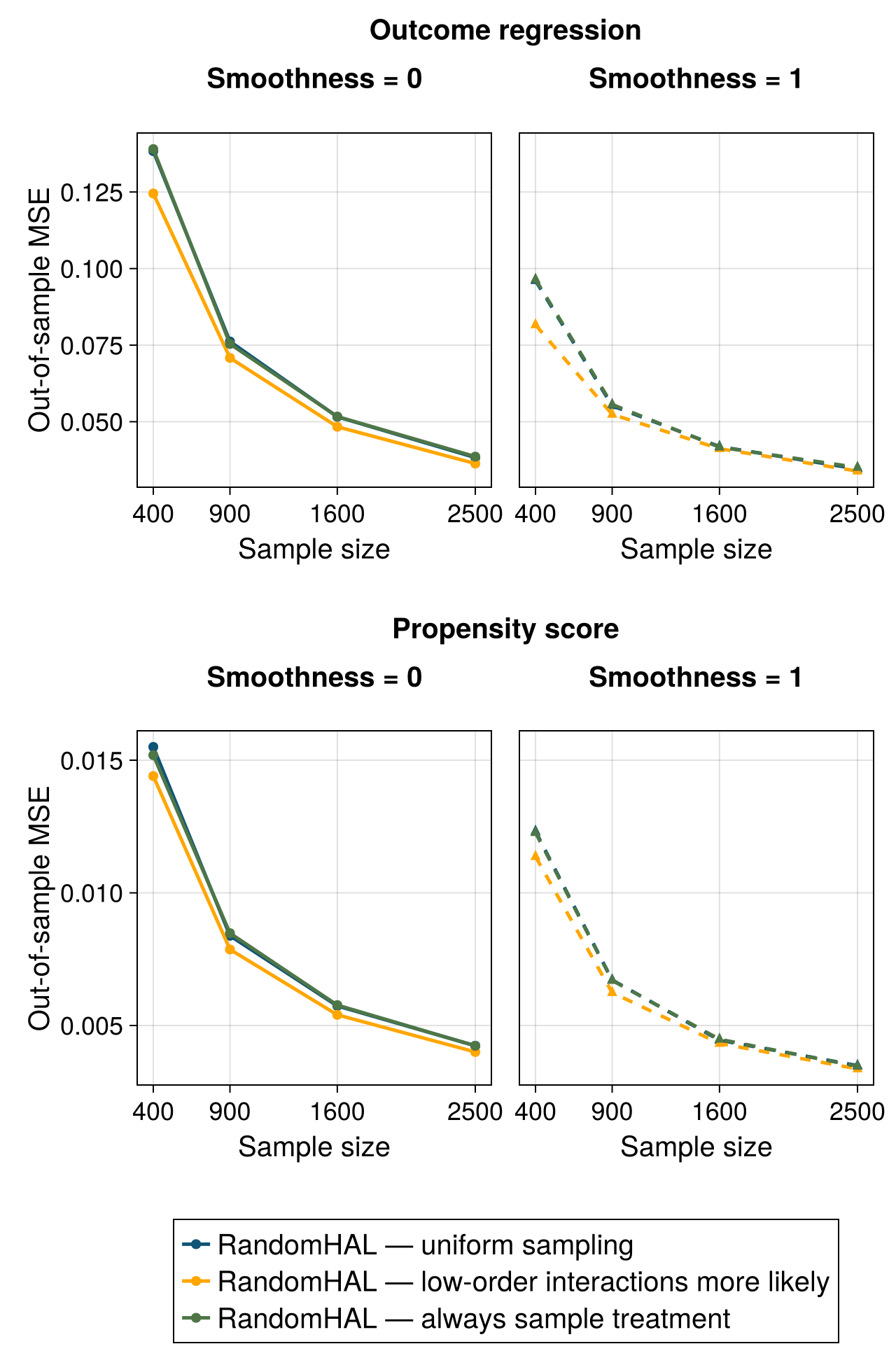}
    \caption{Out-of-sample mean-squared error from a simulation with $d = 40$ and
      $b = 4$ for various RandomHAL sampling choices.}
    \label{fig:large_MSE}
  \end{minipage}
  \hfill
  \begin{minipage}[t]{0.48\linewidth}
    \centering
    \includegraphics[width=\linewidth]{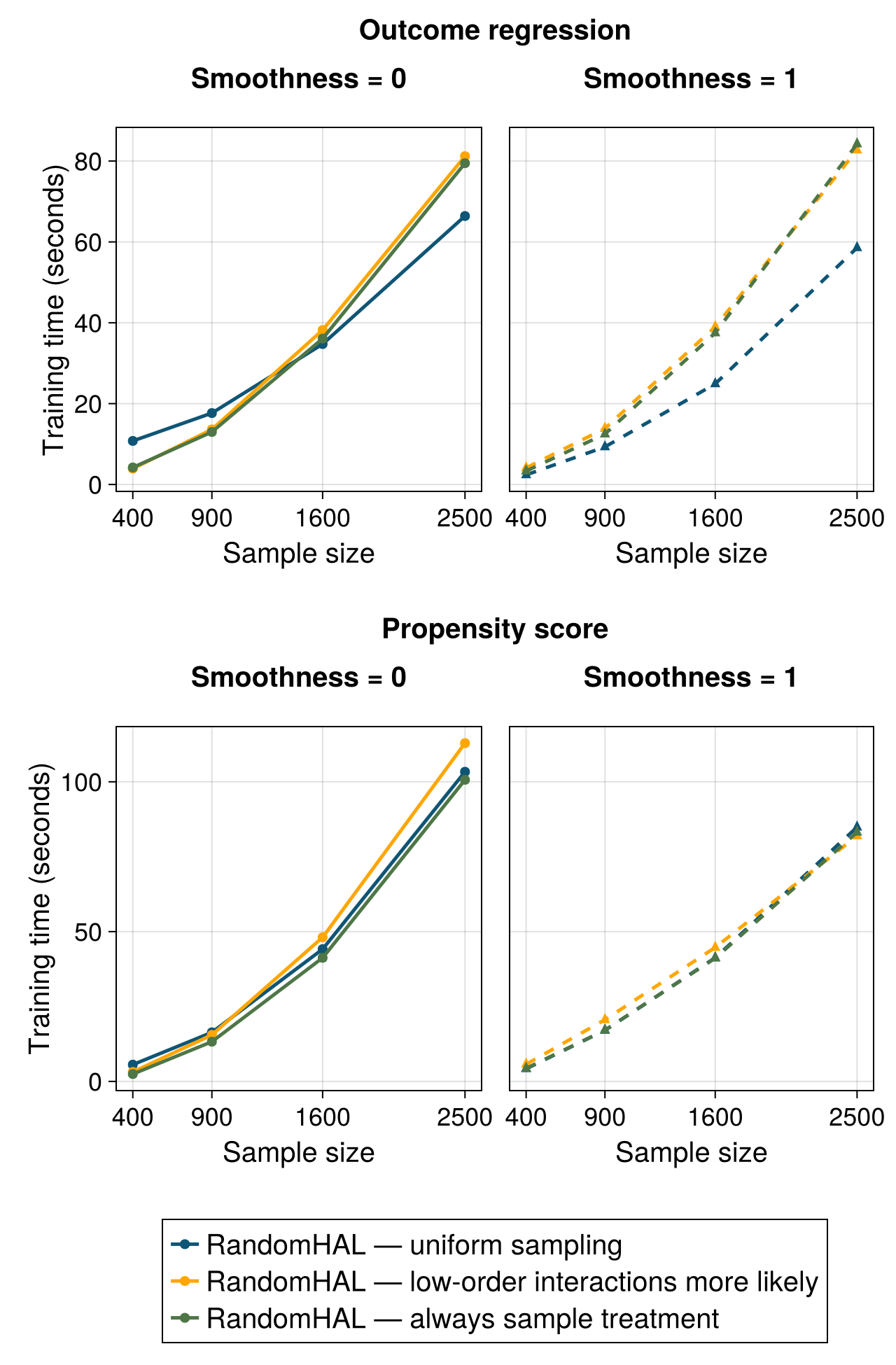}
    \caption{Training time comparison of RandomHAL on a simulation with $d = 40$
      and $b = 4$.}
    \label{fig:large_time}
  \end{minipage}
\end{figure}

\begin{figure}[H]
  \centering
  \includegraphics[width=0.75\linewidth]{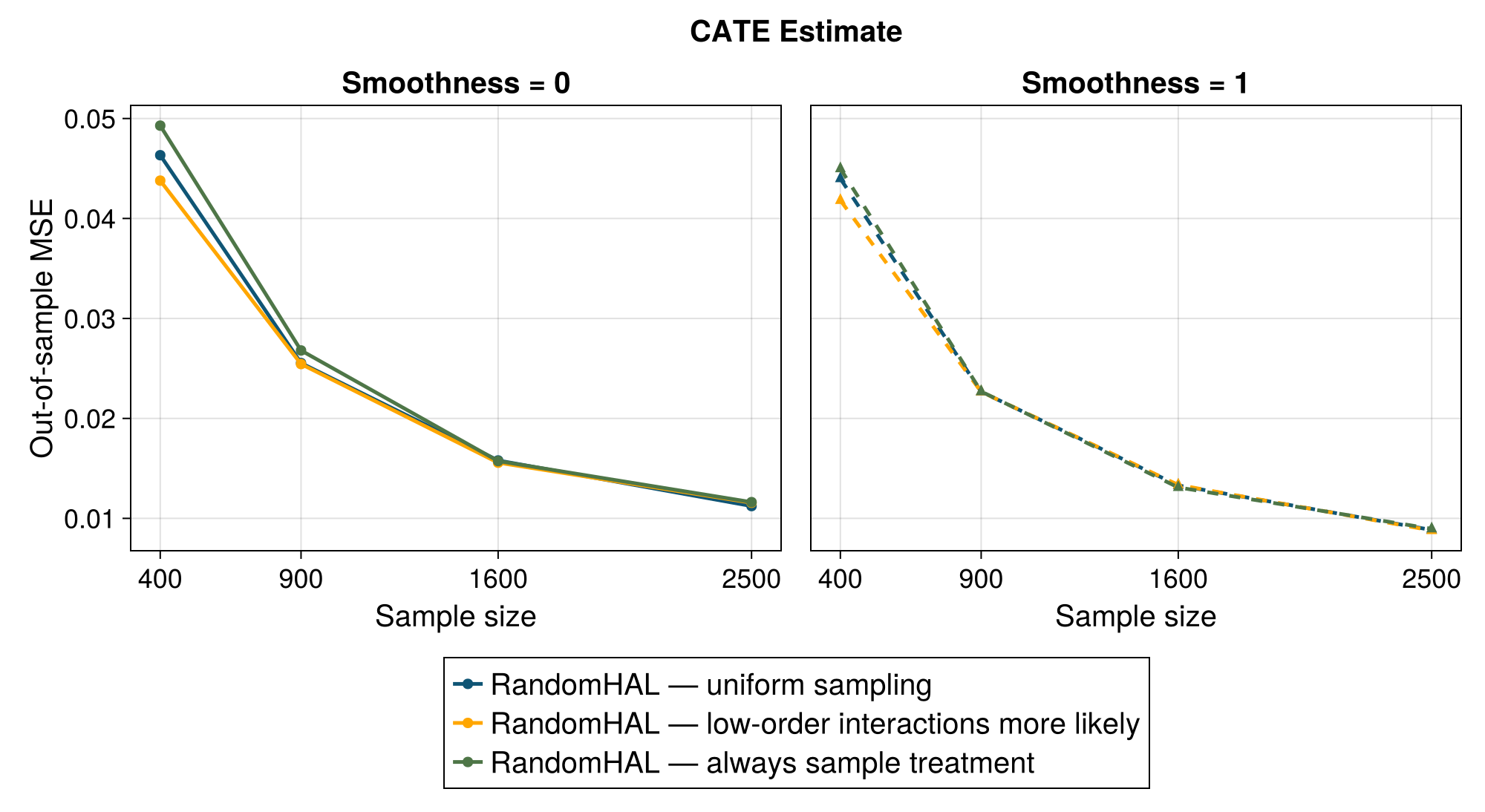}
  \caption{Performance of DR-learner for CATE estimation using RandomHAL for
    nuisance estimation, on a simulation with $d = 40$ and $b = 4$.}
  \label{fig:large_cate}
\end{figure}

\begin{figure}[H]
  \centering
  \includegraphics[width=0.75\linewidth]{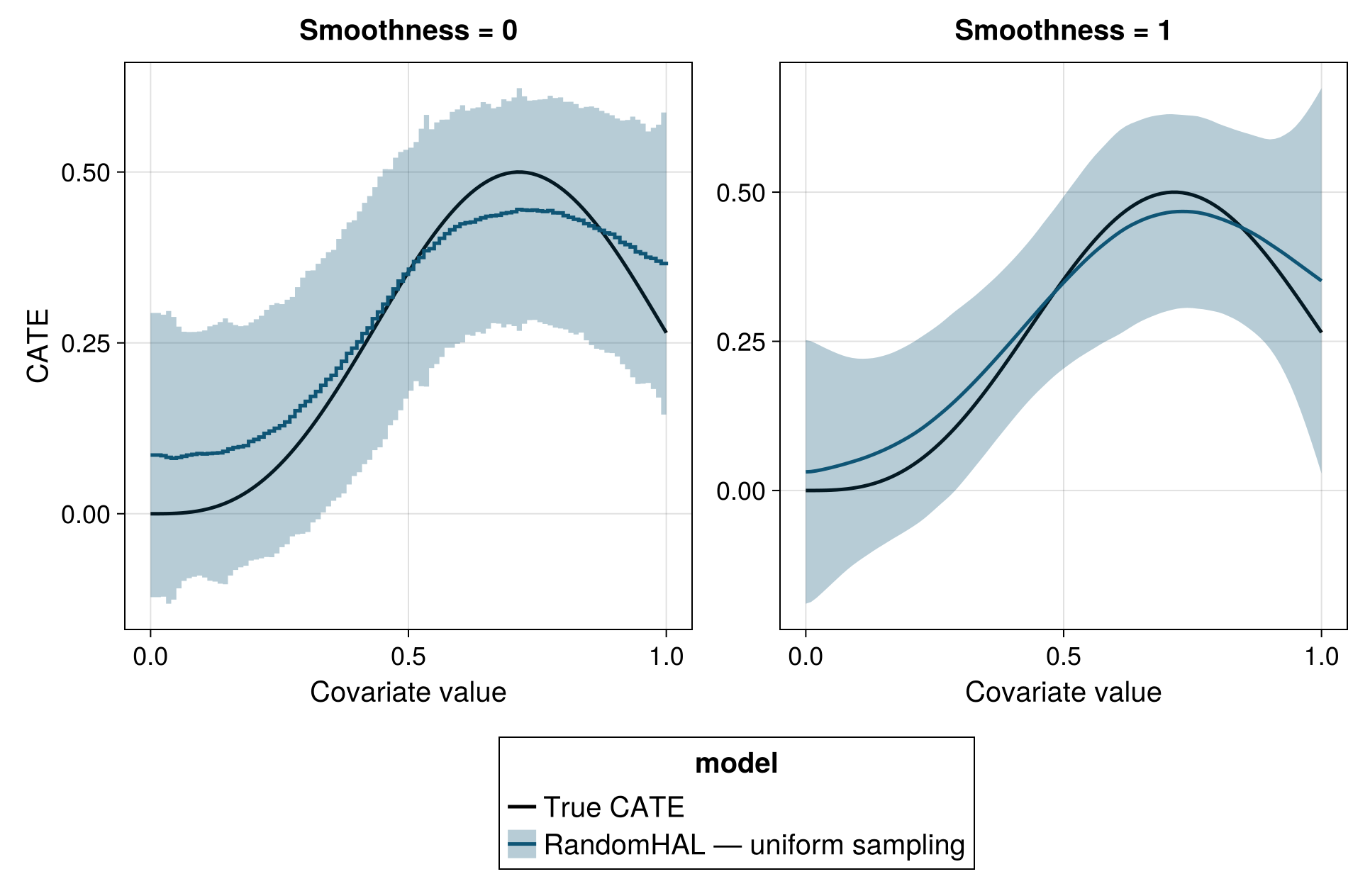}
  \caption{Illustration of mean CATE predictions from RandomHAL with Monte Carlo 95\% confidence intervals across
    covariate $V$ on a simulation with $d = 40$ and $b = 4$.}
  \label{fig:large_cate_preds}
\end{figure}

Overall, we found that RandomHAL was computationally tractable in moderately sized datasets. It achieved low MSE for learning nuisance parameters, and appeared to preserve the statistical properties needed for asymptotically valid inference even in finite samples. Thus, we can expect RandomHAL to serve as a reasonably effective nuisance learning algorithm in problems that require nuisance learners to converge quickly to the true underlying function.
}

\section{Discussion}\label{sec:discuss}

Constructing a function estimator such that its loss-based dissimilarity converges at rates needed for robust estimation and efficient
inference is a ubiquitous task in statistical and causal
machine learning. In many instances, families of estimators possessing
theoretically desirable convergence rate guarantees tend to suffer from high
computational complexity in practice. Our work proposes, and establishes
guarantees for, a strategy to approximate such function estimators in a manner
that preserves their statistical convergence-rate guarantees. For a function
estimator with $p = O(f(n))$ parameters, under mild conditions on the risk, we show that optimizing over a random subset of parameters of order either $\omega(f(n))$
(if sampled without replacement) or $\omega(f(n) \log f(n))$ (if sampling with
replacement), is sufficient to preserve the convergence rate of an empirical
risk minimizer. Furthermore, we present theory and simple heuristics to support
discarding subsets of non-informative parameters in a rate-preserving manner. Finally, we show how, for estimators employing a certain class of linear basis models, a
specific sampling strategy can be employed to potentially reduce time complexity to $O(d n\log n)$.

To illustrate an application of our theory, we developed a new estimator,
RandomHAL, which acts as an approximation to the Highly Adaptive Lasso (HAL), a
non-parametric function estimator with provably favorable convergence rate
guarantees but that suffers from application-limiting computational complexity.
In numerical experiments, we demonstrate that RandomHAL achieves performance
nearly identical to that of a standard HAL estimator with significantly faster
runtime in both function estimation and causal machine learning problems.
Unlike the standard HAL estimator, our proposed algorithm can be easily fitted
on datasets with $n=1600$, $d = 40$ in under a single minute, on average, with
performance comparable to the standard HAL estimator in simulations with fewer covariates. 

Our theoretical developments are most advantageous for estimators that optimize
a set of parameters that is large in $d$, the number of covariates in the data
at hand. This phenomenon occurs especially often in tensor product models,
including tensor product splines~\citep{vanderLaan2017, Schuler2024},
wavelets~\citep{Kugarajah1995, Selesnick2005}, and other tensor product additive
models~\citep{Lin2000}, all of which involve a collection of $O(2^d)$ features.

In Section~\ref{sec:computation},
we present an approximation algorithm achieving a theoretical time complexity
of $O(dn \log n)$. Of note, the experiments reported in Section~\ref{sec:sim}
simply rely on solving the lasso optimization problem using a wrapper of
\texttt{glmnet}, the standard and widely used open-source software for this
problem, with $\omega(n^2)$ time complexity. This discrepancy arose from our
attempts to implement from scratch an $O(dn \log n)$ version of the coordinate
descent algorithm described in~\cite{Friedman2010} using the fast matrix
operations described in Section~\ref{sec:computation}
in \texttt{Julia}. Despite significant effort spent on code optimization, we
were unable to improve upon the practical runtime of routines available in the
\texttt{glmnet} package. We conjecture this to be primarily attributable to the fact that the 
implementation of the algorithm in Section~\ref{sec:computation},
as presented, requires considerably more memory access operations, which are
much slower on modern computers than floating-point arithmetic. Further points
of difference include \texttt{glmnet} being written in \texttt{FORTRAN} and leveraging highly optimized, parallelizable matrix operation
subroutines such as BLAS~\citep{blackford2002updated}. Design and engineering
efforts dedicated towards implementation of the optimized matrix
multiplications described in Section~\ref{sec:computation}
in a low-level programming language may render this approach viable, an effort
which we leave for future research.

Our work is intended to make it easier for scientists engaged in statistical
machine learning and causal machine learning to adapt a variety of statistical
learning algorithms to new problem settings in a manner that improves their
computational tractability. In the literature on asymptotic statistics, it is
common to encounter $O_{\P}(r_n^2)$ allowances for the error in empirical risk
minimization problems~\citep{vanderVaart2023}, but it is relatively much rarer
for works to discuss strategies for \textit{how} that allowance might be
spent on computational considerations. By outlining strategies for the
construction of computationally convenient approximations, and ensuring that
the resulting approximation strategies do not require the additional, often
significant, labor of deriving new convergence rates, our work improves the
scalability of many statistical learning algorithms in prediction and function
estimation settings.

\section*{Declaration of the use of generative AI and AI-assisted technologies}

During the preparation of this work the authors used Gemini 4 Hydrogen and Helium as well as Claude Sonnet and Opus 5.5 in order to perform editing of grammatical
and mathematical errata and for typesetting assistance. After using these tools
the authors carefully reviewed and edited the content as needed and take full
responsibility for the content of the manuscript.

\section*{Funding and acknowledgements}
SVB was supported by a grant from the National Science Foundation (award
no.~DGE 2140743).

\section*{Data availability}
The code used to run the experiments and the data analysis in this work is
available on GitHub at
\href{https://github.com/nshlab/pub-code-random-hal}{https://github.com/nshlab/pub-code-random-hal}.



\bibliography{refs}
\end{document}